\documentclass[lettersize,journal]{IEEEtran}
\usepackage{amsmath,amsfonts}
\usepackage{algorithm}
\usepackage{array}
\usepackage[caption=false,font=normalsize,labelfont=sf,textfont=sf]{subfig}
\usepackage{textcomp}
\usepackage{stfloats}
\usepackage{url}
\usepackage{verbatim}
\usepackage{graphicx}
\usepackage{cite}
\usepackage{xcolor}
\usepackage{float}
\usepackage{booktabs}
\usepackage{amsthm}
\usepackage{threeparttable}
\newtheorem{remark}{Remark}
\newtheorem{assump}{Assumption}
\usepackage{algorithm}
\usepackage{algpseudocode}

\newtheorem{innerproblem}{Problem}

\makeatletter
\newenvironment{problem}[1][]
{%
  \begingroup
  \def\problemarg{#1}%
  \ifx\problemarg\@empty
  \else
  \fi
  \begin{innerproblem}%
}
{%
  \end{innerproblem}%
  \endgroup
}
\makeatother

\newtheorem{innerconstraint}{Constraint}

\makeatletter
\newenvironment{constraint}[1][]
{%
  \begingroup
  \def\constraintarg{#1}%
  \ifx\constraintarg\@empty
  \else
  \fi
  \begin{innerconstraint}%
}
{%
  \end{innerconstraint}%
  \endgroup
}
\makeatother

\newtheorem{definition}{Definition}
\newtheorem{proposition}{Proposition}
\newtheorem{lemma}{Lemma}
\newcommand{\mc}[1]{\mathcal{#1}} % short for \mathcal{ . }
\newcommand{\mb}[1]{\mathbb{#1}} % short for \mathbb{ . }
\newcommand{\norm}[1]{\left\Vert#1\right\Vert} % short for norm || . || operator
\newcommand{\cb}[1]{\left\{#1\right\}} % short for curly { . } braces 
\newcommand{\rcb}[1]{\left[#1\right]} % short for rectangular [ . ] braces
\newcommand{\rb}[1]{\left(#1\right)} % short for round ( . ) braces 

\newcommand{\pth}[1]{\mc P\rb{s_{#1}, \Delta_{#1}}}

\begin{document}

\title{Multi-Agent Routing and Scheduling: Mitigating the Combinatorial Complexity of Route-Dependent and Disjunctive Constraints}

\author{Dhananjay Tiwari\textsuperscript{1},
Srinivasa Salapaka\textsuperscript{2}%
\thanks{Authors are with the Department of Mechanical Science and Engineering,
University of Illinois Urbana-Champaign, Urbana, IL, USA.
E-mail: \textsuperscript{1}dtiwari2@illinois.edu;
\textsuperscript{2}salapaka@illinois.edu.}%
}



\maketitle

\begin{abstract}

Multi-agent transportation planning requires jointly selecting routes and schedules subject to travel-time bounds and temporal separation at shared resources. Enforcing travel-time bounds on unselected routes can create artificial infeasibility. Alternative traversal orders at shared resources give rise to disconnected feasible regions that hinder continuous optimization. To address both challenges, we extend the Parameterized Sequential Decision-Making (Para-SDM) framework based on the maximum entropy principle (MEP). We introduce stage-wise auxiliary speeds with route-independent bounds and penalize discrepancies between scheduled and speed-implied travel times at each transition. When these penalties vanish along a selected route, the original travel-time bounds hold. The additive penalties enable Bellman-type recursions to aggregate costs and compute exact objective gradients under the Markov routing model without explicitly enumerating exponentially many trajectories. An annealing-dependent relaxation connects regions corresponding to alternative traversal orders during exploration and progressively restores the original separation requirements. We use MEP-derived visitation probabilities to prune pairwise separation constraints at nodes that two agents are unlikely to share. A control barrier function--control Lyapunov function (CBF--CLF) optimizer solves the resulting sequence of continuous optimization problems. Experiments show travel times comparable to those obtained with Gurobi's mixed-integer linear programming solver. On moderate to large instances where Gurobi returned no solution under the tested conditions, our method reduced total travel time by approximately \(6\%\)--\(26\%\) relative to sequential routing and scheduling heuristics. Within the same MEP framework, it achieved up to a \(10\times\) speedup over SLSQP and solved larger instances where SLSQP failed.

\end{abstract}


\section{INTRODUCTION}

\subsection{Motivation and Research Gap}
Intelligent transportation systems increasingly rely on the coordinated operation of multiple autonomous or semi-autonomous agents over shared infrastructure. 
Examples include 
connected and autonomous vehicle fleets \cite{wang2024real, poinsignon2022autonomous}, 
unmanned aerial vehicle traffic management \cite{stuive2024airspace}, 
robotic delivery networks \cite{chen2024delivery, ostermeier2025truck}, warehouse and port mobility systems \cite{liu2025warehouse}, rail and airport ground operations \cite{dahanayaka2026gate, beke2023routing}, and emergency-response transportation networks \cite{bodaghi2020multi}. In these systems, efficient operation requires more than determining feasible routes between origins and destinations. Agents must also coordinate their access to shared infrastructure, such as intersections, corridors, charging stations, and loading resources, while satisfying temporal and resource constraints. These requirements give rise to an integrated routing-and-scheduling problem in which route selection and scheduling decisions are tightly coupled \cite{berghman2023review, dasdemir2025scheduling, sun2023approach}.

The coupling between routing and scheduling has important implications for both solution quality and computational complexity. A route that is shortest in distance may be infeasible or inefficient once time-window, speed-limit, resource-capacity, or conflict-avoidance constraints are considered. Conversely, a schedule optimized over fixed routes may miss substantially better solutions that require changing the underlying paths. 
Consequently, effective multi-agent transportation planning requires jointly optimizing discrete routing decisions and continuous scheduling variables while accounting for route-dependent constraints and conflicts arising from shared-resource usage. Achieving this integration at scale remains challenging because routing choices determine which constraints apply, scheduling decisions determine when conflicts occur, and the interactions among agents further enlarge the search space.

Existing approaches often manage this complexity by imposing a hierarchy between routing and scheduling subproblems. Some methods first compute spatial paths and then adjust service times to resolve conflicts, as in conflict-based search variants \cite{CBS_sharon2015conflict, mapf_utm_japan_ho2019multi}, waypoint-based heuristics \cite{nguyen2023multi}, and column-generation approaches \cite{lam2022branch}. Other transportation management formulations fix candidate routes in advance and optimize only the schedules or resource assignments \cite{jaitly2025milp, sun2024dynamic}. Although computationally attractive, these approaches bias the final solution toward the initial routing or scheduling choice \cite{baranwal2016vehicle, flpo_amber}. For large-scale multi-agent transportation networks, where feasible schedules may depend strongly on the selected routes, such decoupling leads to avoidable congestion, excessive delay, or infeasible conflict-resolution decisions.

% A second limitation of existing approaches is the need to explicitly enumerate route-dependent constraints.
A further challenge is that routing decisions determine which
scheduling constraints must be satisfied. Travel-time and precedence
requirements apply only to transitions along the selected path;
requirements associated exclusively with unselected alternatives need
not be satisfied. For example, two alternative routes between the
same origin and destination can imply different, even disjoint,
admissible arrival-time intervals. Either route may be individually
feasible, while imposing both sets of requirements simultaneously
can make the problem artificially infeasible. Thus, the challenge is
not simply the number of constraints: their applicability must be
determined jointly with the route. A direct path-indexed formulation
must associate each candidate trajectory with its own temporal
requirements, which becomes burdensome as the number of possible
trajectories grows \cite{montoya2010mixed}.
% explicitly representing all possible path-dependent precedence constraints can grow combinatorially \cite{montoya2010mixed}.

The issue of path-dependent constraints becomes more severe in multi-agent settings, where the feasibility of one agent's path may depend on the timing and routing choices of other agents using the same infrastructure; for instance, in rail networks two or more vehicles may require access to multiple common intersections.
% A further challenge is conflict and congestion management, especially because multiple agents may attempt to occupy the same node, link, corridor, or service resource at overlapping times.
Avoiding such conflicts typically requires disjunctive scheduling constraints, where either one agent must pass before another or the reverse ordering must hold. Such logical constraints are prominent in logistics and planning problems~\cite{jaitly2025milp, montoya2010mixed, lamorgese2019noncompact, CP_MILP_MAMP}. Mixed-integer and big-$M$ formulations can encode these alternatives~\cite{bienstock1996computational}, but they often introduce many binary variables and may suffer from weak relaxations or numerical sensitivity~\cite{bertsimas2021unified, kronqvist2025p}. This difficulty is compounded by the rapid growth of potential conflicts: in a network with \(N\) agents, every shared resource may generate \({N \choose 2}\) pairwise interactions, although only a small fraction are typically active in practice~\cite{ho2019multi}. Efficiently exploiting this sparsity requires mechanisms that distinguish likely conflicts from inactive ones without compromising global optimality. 

% Several approaches based on nonlinear optimization have been proposed to hand nonlinear optimization and penalty-based formulations can be computationally cheaper, but their performance depends strongly on penalty tuning and may provide inconsistent convergence behavior. 

% These challenges motivate a joint routing and scheduling framework that avoids auxiliary binary variables for pairwise conflicts and exhaustive enumeration of path-dependent constraints.

% In this paper, study Multi-Agent Integrated Routing and Scheduling (MIRS) over transportation networks, seeking routes and continuous schedules for agents with distinct origins, destinations, and deployment times that minimize global transportation cost while satisfying route feasibility, timing, and collision-avoidance requirements.

% \textcolor{red}{Highlight the fact that often a challenge is solve multiple of these problems at once - existing frameworks do not do this, we are trying to address all of them together. i) Multiple NP-hard in one problem ii) combinations of multiple problem (which is power of Para-SDM) iii) Scheduling and routing is an instantiation of one of the problems iv) Often we need to solve these problems again and again with dynamic scenarios (We are trying to enable it via Para-SDM by exploiting its algebraic structure) v) Instead of conclusion, have analysis and discussion - talking about which expects can extended in what way, what generalizations we can offer, and why this work is very important - for instance dynamic solvability, robustness, sensitivity analysis.}

\subsection{Parametrized Sequential Decision Making}
The challenges above motivate optimization frameworks that can jointly handle discrete network decisions and continuous design variables within a unified formulation. Parametrized Sequential Decision-Making (Para-SDM) provides a natural foundation for this purpose by representing discrete actions, such as route selections, together with continuous parameters, such as schedules and resource allocations, that must be co-optimized. 
% Formally, let  $a \in \mathcal{A}$ denote a discrete action and $Y \in \mathbb{R}^d$ denote a vector of continuous parameters. The objective is to determine an optimal parameter vector $Y^\star$ and  optimal action $a^\star$ that minimize a cost function $D(a,Y)$. 
Formally, let $\eta \in \mathcal{H}$ denote a discrete decision
configuration, such as a collection of agent routes, and let
$Y \in \mathbb{R}^d$ denote a vector of continuous parameters.
The objective is to jointly determine
\[
(\eta^\star,Y^\star)
\in \operatorname*{arg\,min}_{\eta\in\mathcal{H},\,Y}
D(\eta,Y),
\]
subject to the applicable constraints.
Because the discrete action space can grow exponentially with problem size, Para-SDM problems remain computationally challenging despite this unified representation. Recent work \cite{flpo_amber, parasdm_amber} adopts a stage-wise viewpoint that reformulates the decision-making problem over the space of paths into a sequence of decisions over a much smaller space of nodes at each stage. It further incorporates the maximum entropy principle (MEP) \cite{jaynes2003probability} to relax combinatorial decisions $\eta$ into probabilistic policy assignments $\Pi$, yielding a sequence of nonlinear optimization problems solved via deterministic annealing \cite{rose2002deterministic, baranwal2022unified}. At each annealing stage parameterized by $\beta_n > 0$, solving the nonlinear problem yields a locally optimal solution $Y^*_{\beta_n}$, which then serves as the initial condition for the subsequent stage $\beta_{n+1} > \beta_n$. Notably, applying MEP yields a closed-form expression for the soft path assignments $\Pi$ in terms of $Y$, significantly reducing the dimensionality of the optimization space. Applications to facility location and path optimization have demonstrated the promise of this framework for combinatorial network planning \cite{baranwal2022unified}.

\subsection{Our Scope and Contributions}

We extend parametrized sequential decision making (Para-SDM) to
multi-agent integrated routing and scheduling (MIRS) on transportation
networks. The planner jointly selects routes and waypoint passage times
to minimize total travel time. Route selection determines which
corridor travel-time bounds apply and which agents share a waypoint.
At each shared waypoint, the required separation admits distinct
passage orders. We develop a maximum entropy principle (MEP) framework
that addresses these dependencies through four contributions.

\begin{enumerate}
    \item \textbf{Stage-wise reformulation of travel-time constraints.}
    We introduce one bounded speed \(v_a^k\) for agent \(a\) at stage
    \(k\), shared across all candidate outgoing corridors. For a
    corridor \((i,j)\) of length \(\ell_{ij}\), the stage cost uses
    the implied travel time \(\ell_{ij}/v_a^k\) and penalizes the
    squared discrepancy between this time and the scheduled duration
    \(\theta_{aj}-\theta_{ai}\). This replaces path-indexed precedence
    constraints with route-independent speed bounds and additive
    transition costs. A zero discrepancy on a selected corridor
    recovers its original travel-time bounds. A finite penalty permits
    a residual timing error.

    \item \textbf{Bellman recursions for route costs and schedule
    gradients.}
    At each annealing stage, the Gibbs policy weights candidate routes
    by their penalized costs. Because these costs are additive, routes
    that reach the same state with the same admissible continuations
    share a cost-to-go calculation. We use this structure to evaluate
    the free energy and its exact gradients with respect to schedules
    and speeds without enumerating complete routes.

    \item \textbf{Separation relaxation and visitation-based pruning.}
    We relax shared-waypoint separation early in annealing so that the
    planner can reverse a passage order, then tighten the requirement
    as route probabilities concentrate. We also use the routing policy
    to estimate the probability that two agents visit the same
    waypoint. This estimate identifies pairwise constraints to prune,
    while individual visitation probabilities identify inactive
    waypoint schedule variables. For retained pairs, the scheduled
    passage times determine whether a conflict occurs.

    \item \textbf{First-order optimization across annealing stages.}
    We extend the single-stage control barrier function--control
    Lyapunov function (CBF--CLF) method
    of~\cite{our_cbf_bayati2025control} to multi-stage routing.
    The solver combines the free-energy gradient from the Bellman
    recursion with constraint gradients to update schedules and
    speeds. These updates target a Karush--Kuhn--Tucker point of each
    relaxed problem and avoid repeated Hessian approximations and
    quadratic subproblem solves.
\end{enumerate}

On instances solved by Gurobi, the proposed method attained comparable
travel-time costs. Across most tested configurations, joint planning
reduced mean total travel time by approximately \(6\%\)--\(26\%\)
relative to prioritized scheduling on fixed shortest paths. Within
the MEP formulation, the CBF--CLF solver achieved speedups of up to
\(10.0\times\) over SLSQP and returned solutions on larger instances
for which SLSQP did not converge under the tested conditions. Checks
against the original travel-time and separation constraints revealed
small residual violations in some larger instances.

% The paper is organized as follows - Section~\ref{sec:problem_formulation} formulates MIRS framework. Section~\ref{sec:problem_reformulation} proposes problem reformulations and the MEP-CBF solution approach. Section~\ref{sec:simulations_and_results} shows simulation results and Section~\ref{sec:conclusion} concludes the paper.

\section{Multi-Agent Integrated Routing and Scheduling}\label{sec:problem_formulation}
\subsection{Problem Setting}

We motivate MIRS through Advanced Air Mobility (AAM), where highly automated aircraft share urban airspace for passenger transport, cargo delivery, and emergency response \cite{guo2024advanced}. Proposed networks of \textit{vertiports} linked by predefined \textit{air corridors} naturally admit a graph representation, with nodes and edges capturing shared infrastructure \cite{uamConOpsFAA2,aubuchon2022multi,lieb2024comparative,lascara2019urban,muna2021air}. 
% This structure motivates a high-level planner that jointly coordinates routes, schedules, and resource access across the network.
Coordinating operations over such networks requires jointly determining agents' routes, traversal times, and access to shared resources.
Each agent selects a route and resource-access schedule for its assigned origin-destination pair to optimize network metric such as total travel time, energy and congestion while avoiding conflicts. 
% We transform the directed network graph into a stage-wise representation (Fig.~\ref{fig:network_and_stagewise_framework}) for joint routing and scheduling under travel-time, precedence, and collision-avoidance constraints.
AAM provides a motivating application; the formulation applies more generally to transportation networks whose temporal and resource-access requirements can be represented by the constraints discussed in the following subsection.

\subsection{Network Model and Decision Variables}
%\subsection{Setup}
\paragraph{Graph-based representation}
We model the transportation network as a directed graph with nodes \(\mathcal V=\{1,\ldots,M\}\) and adjacency matrix \(A\in\{0,1\}^{M\times M}\), where \(A_{ij}=1\) if a transition from \(i\) to \(j\) is feasible and \(0\) otherwise. Each feasible transition has traversal length \(\ell_{ij}\).
A set of agents \(\mathcal A_N=\{1,\ldots,N\}\) traverses the network. Each agent \(a\) enters at node \(s_a\in\mathcal V\) at time \(t_a^0\ge0\) and travels to destination \(\Delta_a\in\mathcal V\), subject to collision-avoidance constraints at shared nodes. We model routing decisions via the following stage-wise sequential decision-making architecture.

% \begin{figure}[thpb]
%   \centering
%   \framebox{\parbox{2.8in}{
%   \includegraphics[scale=0.35]{UAV_scheduling_routing_sketch.png}}}
%   \caption{A network of agents and nodes for simultaneous scheduling and routing. (PLACEHOLDER FIGURE)}
%   \label{fig:problem_sketch}
% \end{figure}
\begin{figure}
    \centering
    \includegraphics[width=0.8\linewidth]{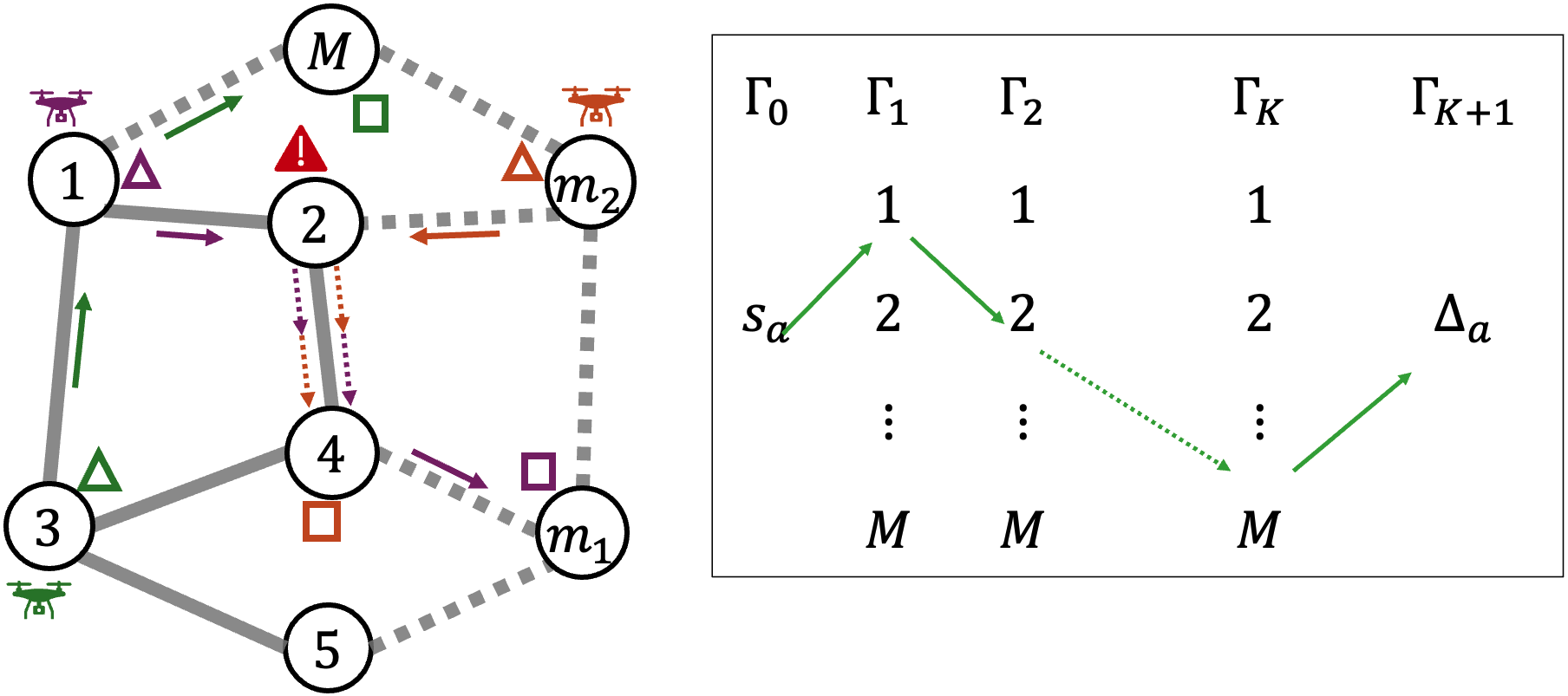}
    \caption{Left: $3$ agents with start--goal pairs green $(3,M)$, purple $(1,m_1)$, and orange $(m_2,4)$. Triangles/squares mark starts/goals; solid/dotted colored arrows indicate actual/prospective paths. Purple and orange meet at node~$2$; require coordinated traversal of edge $2\rightarrow4$. Right: stage-wise route model with $K$ intermediate stages, between start $s_a\in \Gamma_0$ to goal $\Delta_a\in \Gamma_{K+1}$.}
\label{fig:network_and_stagewise_framework}
\end{figure}

% \begin{figure}[tbhp]
%     \centering
%     \includegraphics[width=0.7\linewidth]{UAV_scheduling_routing_sketch.png}
%     \caption{Example network with three agents and eight nodes. Start--goal pairs are Green $\rb{3,7}$, Purple $\rb{1,6}$, and Orange $\rb{5,4}$. The arrows illustrate one possible set of agent paths among many alternatives. When Purple and Orange both traverse node $2$, a scheduling decision determines the traversal order on edge $2 \rightarrow 4$.}
%     \label{fig:UAV_scheduling_routing_sketch}
% \end{figure}

\paragraph{Stage-wise Representation} 
Following Para-SDM \cite{flpo_amber,parasdm_amber}, we represent each route as a sequence of node selections over a finite horizon. Each agent selects a node \(\gamma_k\in\mathcal V\) at each of \(K\) intermediate stages (see Fig.~\ref{fig:network_and_stagewise_framework}, right). The feasible paths from a start \(s\in\mathcal V\) to a goal \(\Delta\in\mathcal V\) are
\begin{eqnarray}\nonumber
\mathcal P(s,\Delta):=
\left\{
\gamma = (\gamma_0,\gamma_1,\ldots,\gamma_K,\gamma_{K+1})
\;\middle|\;\right.&&  \\   \gamma_0=s,\ \gamma_{K+1}=\Delta,
A_{\gamma_k\gamma_{k+1}}=1,\ \forall k=0,\ldots,K
\}.\nonumber&&
\end{eqnarray}
Note that $\mc P\rb{s,\Delta}$ consists of fixed-length paths with $K$ intermediate stages. If $\gamma_q = \Delta, $ for some $q \leq K,$ then $\gamma_k = \Delta$ for all $ k\geq q,$ with $A_{\Delta\Delta} = 1.$ The horizon $K$ is chosen sufficiently large so that all agents reach their destinations within $K$ stages (e.g., $K=M$). 

\begin{assump}
    \label{assump:simple_paths}
    We assume $\mc P\rb{s,\Delta}$ consists of simple paths in which each node is visted at most once. Repeated destination entries used for padding are exempt from this restriction.
\end{assump}

% For each agent \(a \in \mathcal A_N\) with start–goal pair \((s_a,\Delta_a)\), the corresponding feasible path set is denoted by $
% \mathcal P(s_a,\Delta_a).$ Note that \( \mathcal P(s_a,\Delta_a) \) consists of fixed-length paths with \(K\) intermediate stages. If \( \gamma_q^a = \Delta_a \) for some \(q \leq K\), then \( \gamma_k^a = \Delta_a \) for all \(k>q\), with \(A_{\Delta_a\Delta_a}=1\). The horizon \(K\) is chosen sufficiently large so that all agents reach their destinations within \(K\) stages (e.g., \(K=M\)). %We henceforth denote any feasible path by \( \gamma^a \in \mathcal P(s_a,\Delta_a) \).
% \begin{figure}[tbhp]
%     \centering
%     \includegraphics[width=0.9\linewidth]{stagewise_transitions.png}
%     \caption{Stage-wise transition model with intermediate horizon length $K$ for the agents moving between their start $s_i \in V$ and goal $\Delta_i \in V.$}
%     \label{fig:stagewise_transitions}
% \end{figure}

% \subsection{Binary Path Assignment}
For each agent \(a\in\mathcal A_N\), the binary mapping \(\eta_a:\mathcal P(s_a,\Delta_a)\to\{0,1\}\) indicates whether path \(\gamma\) is selected: \(\eta_a(\gamma)=1\) if selected and \(0\) otherwise. The collection \(\eta=\{\eta_a\}_{a\in\mathcal A_N}\) represents all routing decisions.
\begin{constraint}
    \label{cons:only_one_path}
    Each agent chooses only one path,
    \(
        \sum_{\gamma \in \pth a} \eta_a(\gamma) = 1, \ \forall a \in \mc A_N.
    \)
\end{constraint}

\paragraph{Scheduling decisions.} We define a schedule matrix \( \theta \in \mathbb{R}^{N \times M} \) as a decision variable, where each entry \( \theta_{aj} \), \( 1 \leq a \leq N \), \( 1 \leq j \leq M \), denotes the departure time of agent \( a \) from node \( j \). 
The actual schedule along a trajectory is obtained by selecting entries of \( \theta \) associated with nodes in the realized path \( \gamma^a \), as determined by \( \eta_a(\gamma^a)=1 \).
% Joint optimization of \( \eta \) and \( \theta \) leads to a mixed discrete–continuous, combinatorial search space due to the exponential growth of \( \mathcal P(s_a,\Delta_a) \) and coupling through coordination and precedence constraints.
The matrix $\theta$ enables simultaneous consideration of all candidate routes and schedules before route selection, supporting efficient exploration and progressive restriction of the feasible set. To maintain tractability, we later introduce a pruning mechanism that removes variables associated with unrealized paths and nodes.

\subsection{MIRS Problem Formulation}
The objective of MIRS is to jointly determine routing decisions \( \eta \) and schedules \( \theta \) that optimize a network-level performance metric while ensuring temporal feasibility and conflict-free operation. Let \( d_\theta^a(\gamma) \) denote the cost incurred by agent \(a \in \mc A_N\) when traversing path \( \gamma \in \mathcal P(s_a,\Delta_a) \) under schedule matrix \( \theta \). The aggregate network cost is defined as
\begin{align}
D(\eta,\theta)
:=
\sum_{a\in\mathcal A_N}
\rho_a
\sum_{\gamma\in\mathcal P(s_a,\Delta_a)}
\eta_a(\gamma)\,
d_\theta^a(\gamma),
\label{eq:network_cost}
\end{align}
where \( \rho_a\ge0 \) is a known weighting coefficient associated with agent \(a\).
A natural choice for the path cost is the total travel time,
\(
d_\theta^a(\gamma)
=
\theta_{a\Delta_a}
-
t^0_a,
\)
which corresponds to the elapsed time between entering and exiting the network. 

\begin{problem}
    \label{prob:MIRS_formulation}
    The resulting MIRS problem is formulated as:
    \(
    \quad \min_{\eta,\theta}
    \
    D(\eta,\theta),
    \)
    subject to constraints: 
    \eqref{cons:only_one_path},
    \eqref{cons:precedence},
    \eqref{cons:start_time},
    \eqref{cons:collision_avoidance}, where  \eqref{cons:precedence}, \eqref{cons:start_time} and \eqref{cons:collision_avoidance} are as follows.
\end{problem}

% The resulting MIRS problem is formulated as
% \begin{align}
% \mathbf{P_1:}\quad
% \min_{\eta,\theta}
% \quad &
% D(\eta,\theta)
% \\
% \text{s.t.}\quad
% &
% \eqref{eq:only_one_path_constraint},
% \eqref{eq:precedence_constraint},
% \eqref{eq:start_time_constraint},
% \eqref{eq:collision_constraint}.
% \nonumber
% \end{align}

\begin{constraint}
\label{cons:precedence}
 Temporal feasibility requires consecutive arrival times along each selected path to satisfy the agent's speed bounds, $\forall a\in\mathcal A_N,\
\gamma\in\mathcal P(s_a,\Delta_a),\ k=0,\ldots,K.$
\begin{align}
\eta_a(\gamma)\frac{\ell_{\gamma_k\gamma_{k+1}}}{v_a^{\max}}
\le
\eta_a(\gamma)
\bigl(\theta_{a\gamma_{k+1}}-\theta_{a\gamma_k}\bigr)
\le
\eta_a(\gamma)\frac{\ell_{\gamma_k\gamma_{k+1}}}{v_a^{\min}},
\label{eq:precedence_constraint}
\end{align}
Here, \(0<v_a^{\min}\le v_a^{\max}\) are the admissible speed bounds, and \(\eta_a(\gamma)\) activates these constraints only for the selected path.
\end{constraint}

\begin{constraint}
\label{cons:start_time}
Each agent must also satisfy its release-time constraint
\(
\theta_{as_a}\ge t_a^0,
\
\forall a\in\mathcal A_N.
\)
\end{constraint}

\begin{constraint} 
\label{cons:collision_avoidance}
Collision avoidance requires $|\theta_{a_1j}-\theta_{a_2j}|\ge\epsilon_j$ for all distinct agents $a_1,a_2\in\mathcal A_N$ visiting a shared node $j\in\mathcal V$, where $\epsilon_j>0$ is the minimum temporal separation.
\end{constraint}

\begin{remark}
Constraint~\eqref{cons:collision_avoidance} applies only when both agents visit node $j$, as determined by the routing decisions $\eta$. Restricting its enforcement to selected routes creates path-dependent constraints whose explicit enumeration is intractable. We therefore initially impose it for all agent pairs at every node, then prune constraints associated with interactions having negligible conflict probability, as described in later sections.
\end{remark}

Problem~\eqref{prob:MIRS_formulation} presents several challenges that make it highly nonlinear, nonconvex, and NP-hard, with widely varying costs across feasible route--schedule configurations, making high-quality solutions difficult to obtain within practical computation times. First, the cost function $D$ couples binary route-selection variables $\eta$ with continuous scheduling variables $\theta$, yielding a mixed-integer optimization problem over a large search space. Each fixed route assignment $\eta$ may admit infinitely many feasible schedules $\theta$, while the number of candidate joint route assignments can grow combinatorially. Specifically, if each agent selects a simple path of at most $M$ edges, this number is bounded above by
\(
\prod_{a\in\mc A_N}
\left(
\sum_{k=1}^{\min(M,|\mathcal V|-1)}
(A^k)_{s_a\Delta_a}
\right),
\)
where $A$ is the graph's binary adjacency matrix. Precedence and collision-avoidance constraints further couple routing and scheduling decisions, restricting feasible combinations.

\begin{figure*}[t]
    \centering
    \begin{minipage}[t]{0.23\linewidth}
        \vspace{0pt}
        \centering
        \includegraphics[width=\linewidth]
        {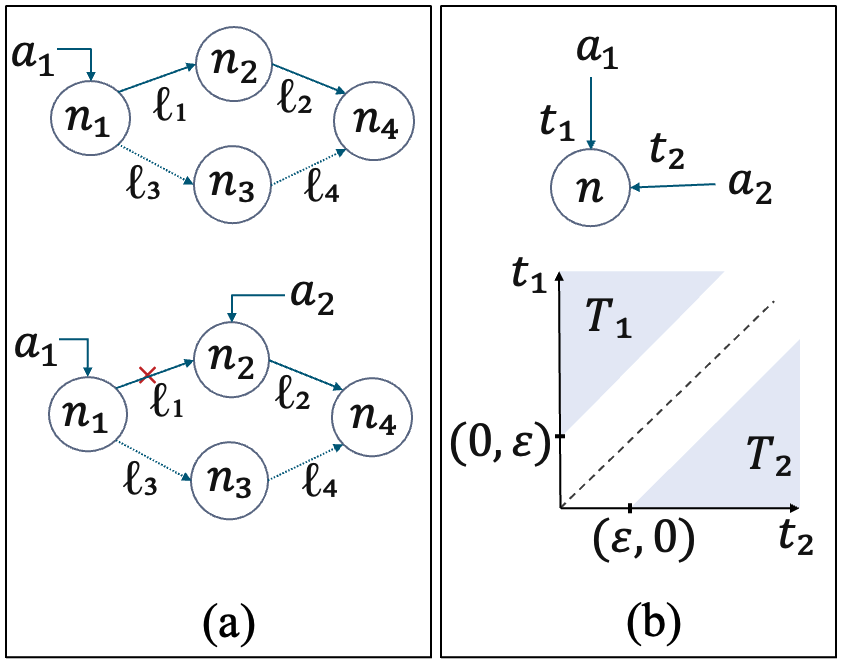}
    \end{minipage}\hfill
    \begin{minipage}[t]{0.75\linewidth}
        \vspace{0pt}
        \caption{Illustration of path-dependent precedence and disjunctive collision-avoidance constraints. (a) Agent $a_1$ travels from $n_1$ to $n_4$ through either $n_2$ or $n_3$, with edge lengths $\ell_1,\ldots,\ell_4$. For speeds $\in \rcb{u,v}$, each selected edge requires $\ell_k/v\le t_{a_i n_{k+1}}-t_{a_i n_k}\le\ell_k/u$. With $\ell_1=\ell_2$, $\ell_3=\ell_4=6\ell_1$, $u=0.2$, $v=1$, and departure time zero, the two routes yield arrival intervals $[2\ell_1,10\ell_1]$ and $[12\ell_1,60\ell_1]$, respectively. Agent $a_2$ introduces a potential conflict at $n_2$, motivating consideration of the alternative route; imposing both routes’ precedence constraints simultaneously would be infeasible. (b) Agents sharing node $n$ must satisfy $|t_1-t_2|\ge\epsilon$, producing disconnected feasible regions $T_1$ and $T_2$, corresponding to $a_2$ passing first and $a_1$ passing first, respectively. Fixing either order restricts the search, while explicitly encoding the disjunction typically introduces binary variables.}
        \label{fig:conflict_and_path_constraints}
    \end{minipage}
\end{figure*}

Constraints~\eqref{cons:precedence} constitute a fundamental requirement in integrated routing and scheduling problems.  Unlike conventional optimization problems with fixed constraints, the active precedence constraints  depend explicitly on the routing decisions $\eta $. 
Consequently, the constraint set itself becomes a decision variable: before determining the routes, it is not known which precedence constraints must be enforced. 
As the number of feasible routes grows, the number of possible precedence relations increases combinatorially, rendering even the enumeration of route-dependent constraints computationally challenging. 
Furthermore, simultaneously enforcing precedence constraints corresponding to multiple candidate routes may lead to artificial infeasibility as constraints associated with different routes can be mutually incompatible (see Fig.~\ref{fig:conflict_and_path_constraints}a). Thus, identifying an appropriate subset of precedence constraints is itself a combinatorial optimization problem, substantially increasing the complexity of the MIRS formulation. 

% % In the document
% \begin{figure}[t]
%     \floatbox[
%         {\capbeside
%          \thisfloatsetup{capbesideposition={right,top},
%                         capbesidewidth=0.55\linewidth}}
%     ]{figure}[\FBwidth]
%     {%
%         \caption{}
%         \label{fig:conflict_and_path_constraints}
%     }
%     {%
%         \includegraphics[width=0.4\linewidth]
%         {conflict_and_path_cons_example.png}
%     }
% \end{figure}

Furthermore, Constraint~\eqref{cons:collision_avoidance} induce disjoint feasible regions in the $\theta$-plane (see Fig.~\ref{fig:conflict_and_path_constraints}b). Handling such disjunctive constraints typically requires the introduction of auxiliary discrete variables - as in big-$M$ formulations used in mixed-integer programming \cite{montoya2010mixed, CP_MILP_MAMP, jaitly2025milp} - which often leads to numerical instability and weak relaxations, thereby further increasing the computational burden of the problem.
Another challenge lies in identifying which agent–node pairs are likely to generate conflicts. Efficiently determining these interacting pairs is essential: failing to do so may unnecessarily enlarge the feasible set or, conversely, over constrain the problem, both of which hinder convergence to high-quality schedules.

% Collectively, these features make Problem~\eqref{prob:MIRS_formulation} highly nonlinear, nonconvex, and NP-hard. The resulting optimization landscape contains many feasible route and schedule configurations with substantially different costs, making it difficult for a general-purpose solver to identify a high-quality solution within a practical amount of time.

\begin{figure*}[t]
    \centering
    \begin{minipage}[t]{0.58\linewidth}
        \vspace{0pt}
        \centering
        \includegraphics[width=0.99\linewidth]
        {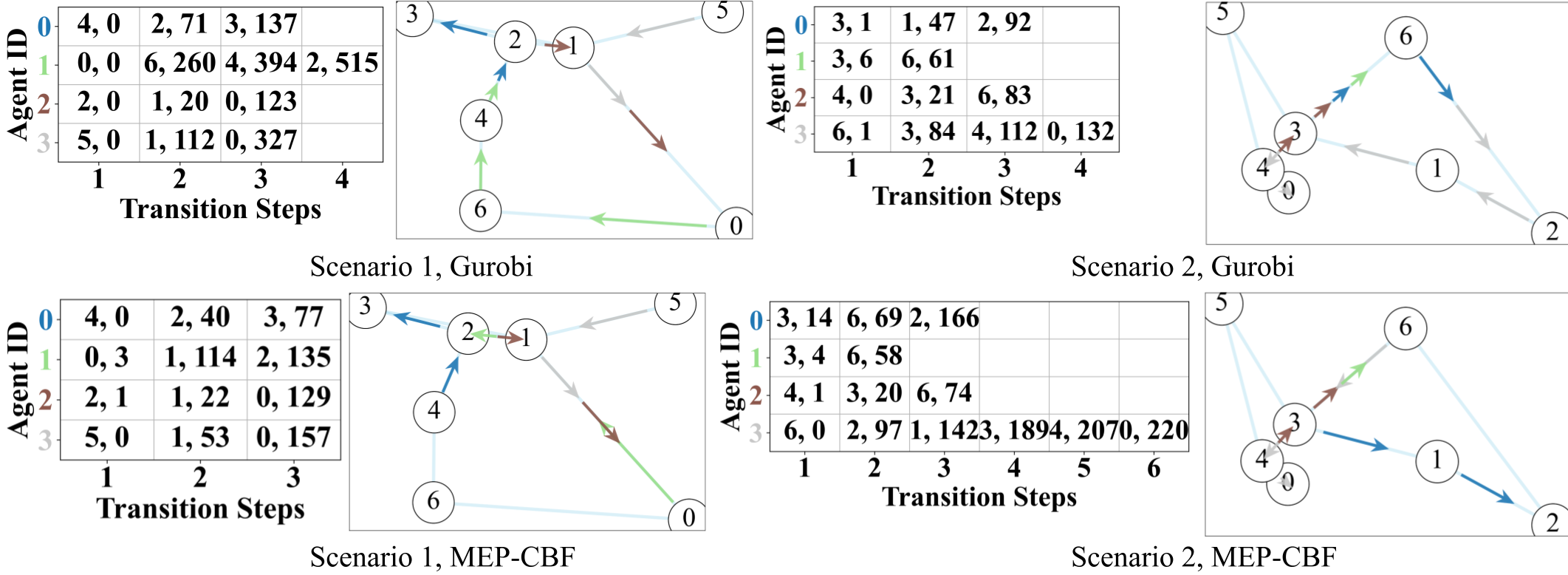}
    \end{minipage}\hfill
    \begin{minipage}[t]{0.39\linewidth}
        \vspace{0pt}
        \caption{Comparison of Gurobi and MEP-CBF for two MIRS instances, each with $4$ agents and $7$ waypoints. Schedule tables list waypoint indices and arrival times (seconds) at successive transition steps; colors identify agents, arrows indicate travel directions, and pale edges show network connectivity. Left: replacing $a_1$'s route $0\rightarrow6\rightarrow4\rightarrow2$ with $0\rightarrow1\rightarrow2$ reduces makespan from $515\text{ s}$ to $157\text{ s}$. Right: replacing $a_3$'s route $6\rightarrow2\rightarrow1\rightarrow3\rightarrow4\rightarrow0$ with $6\rightarrow3\rightarrow4\rightarrow0$ and $a_0$'s route $3\rightarrow6\rightarrow2$ with $3\rightarrow1\rightarrow2$ reduces makespan from $220\text{ s}$ to $132\text{ s}$. Computation takes approximately $3$--$4$ minutes for Gurobi and under $10\text{ s}$ for MEP-CBF.}
        \label{fig:gurobi_compare}
    \end{minipage}
\end{figure*}

Figure~\ref{fig:gurobi_compare} illustrates how even small MIRS instances can be challenging for direct mixed-integer optimization. Within the allotted computation time, Gurobi finds feasible but inefficient route--schedule configurations, while the proposed method identifies alternatives with substantially shorter completion times. The difficulty lies in coordinating route choices with their schedules: satisfying the constraints alone does not ensure efficient network operation.

This observation motivates the proposed MEP--CBF framework, which explores alternative routes while progressively enforcing precedence and conflict-avoidance requirements. 
% Section~\ref{sec:problem_reformulation} develops the formulation, and Section~\ref{sec:simulations_and_results} evaluates its performance across a broader range of scenarios.

% \begin{figure*}
%     \centering
%     \includegraphics[width=0.8\linewidth]{Gurobi_compare.png}
%     \caption{Routing and scheduling for two instances (left and right), each with four agents and seven waypoints. Top: time-limited Gurobi solutions; bottom: MEP-CBF solutions. Each schedule chart is paired with its network routes. Consistent colors identify agents, numbered schedule markers indicate waypoint arrivals, colored arrows show travel directions, and pale edges denote network connectivity. Left: MEP-CBF replaces agent $a_1$'s route $0\rightarrow6\rightarrow4\rightarrow2$ with $0\rightarrow1\rightarrow2$, reducing the overall makespan from over $500\text{ s}$ to approximately $155\text{ s}$. Right: it replaces $a_3$'s route $6\rightarrow2\rightarrow1\rightarrow3\rightarrow4\rightarrow0$ with $6\rightarrow3\rightarrow4\rightarrow0$ and $a_0$'s route $3\rightarrow6\rightarrow2$ with $3\rightarrow1\rightarrow2$, reducing the makespan from approximately $220\text{ s}$ to $130\text{ s}$. Gurobi requires approximately $3$--$4$ minutes of computation; MEP-CBF obtains the illustrated solutions within $10\text{ s}$. Schedule times describe agent motion, not solver runtime; time-axis scales differ across panels.}
%     \label{fig:gurobi_compare}
% \end{figure*}

% \begin{figure*}[tbhp!]
%     \centering
%     % Row 1: CBF
%     \begin{minipage}{0.49\textwidth}
%         \centering
%         \includegraphics[width=\linewidth]{agent_schedule_plot_gurobi_7_4.png}
%     \end{minipage}\hfill
%     \begin{minipage}{0.49\textwidth}
%         \centering
%         \includegraphics[width=\linewidth]{network_plot_gurobi_7_4.png}
%     \end{minipage}
%     \vfill
%     \vspace{0.1cm}
%     {\small (a) Gurobi's Exact Solver}\label{fig:gurobi_7_4}
    
%     \vspace{0.3cm}
    
%     % Row 2: SEQ
%     \begin{minipage}{0.49\textwidth}
%         \centering
%         \includegraphics[width=\linewidth]{agent_schedule_plot_cbf_7_4.png}
%     \end{minipage}\hfill
%     \begin{minipage}{0.49\textwidth}
%         \centering
%         \includegraphics[width=\linewidth]{network_plot_cbf_7_4.png}
%     \end{minipage}
%     \vfill
%     \vspace{0.1cm}
%     {\small (b) Our Approach}\label{fig:seq_combined}
    
%     \vspace{0.3cm}
    
%     \caption{A comparison of our approach with Gurobi's exact solver}
%     \label{fig:compare_gurobi_our_approach}
% \end{figure*}

\section{Problem Reformulations \& MEP Approach}
\label{sec:problem_reformulation}
\subsection{Reformulation of Path-Dependent Precedence Constraints}

% A key contributions of this work is a reformulation of the path-dependent precedence constraints \eqref{cons:precedence} in Problem \eqref{prob:MIRS_formulation}.  Rather than enforcing route-dependent travel-time constraints for every feasible path, we introduce auxiliary average-speed variables and encode temporal feasibility through global speed constraints together with schedule-consistency penalties in the objective function. This reformulation preserves the coupling between routing and scheduling while substantially reducing the complexity of constraint generation and enforcement.

% A variable \( v_a^k \) is introduced that denotes the average velocity of agent \( a \in \mathcal A_N \) at stage \( k \), for \( k=0,1,\ldots,K \). This variable provides a local representation of traversal dynamics along each stage transition. To ensure consistency between routing-induced travel times and the schedule variables, a quadratic penalty is introduced of the form
% \begin{align}
% \left(
% v_a^k - \frac{\ell_{\gamma_k\gamma_{k+1}}}
% {\theta_{a\gamma_{k+1}} - \theta_{a\gamma_k}}
% \right)^2,\label{eq:average_speed_def}
% \end{align}
% which enforces agreement between the effective velocity and the induced temporal displacement, thereby ensuring that precedence constraints are satisfied in a soft sense through the objective function. Here, when $\gamma_q=\Delta_a$ for some $q \leq K$, we set $\frac{\ell_{\gamma_k\gamma_{k+1}}}
% {\theta_{a\gamma_{k+1}} -\theta_{a\gamma_k}},$ for all $k \geq q$ equal to zero. 

The precedence constraints in \eqref{cons:precedence} impose travel-time bounds on each transition of the selected route. Their path-indexed representation requires constraint generation across potentially many routing alternatives. To avoid this explicit enumeration,  we introduce an auxiliary average-speed variable $v_a^k$ for each agent $a\in\mathcal A_N$ and stage $k=0,\ldots,K$, subject to fixed bounds, 
\begin{constraint}
    \label{cons:global_avg_speed}
    \(
        v_a^{\min} \le v_a^k \le v_a^{\max}, \ \forall a,\; \forall k.
        \label{eq:avg_speed_limit}
    \)
\end{constraint}
For each candidate transition, we penalize the discrepancy between the scheduled time difference and the traversal time implied by its length and auxiliary speed. When this discrepancy is zero on every selected physical transition, the speed bounds recover the original travel-time requirements. At finite penalty weights, the formulation provides a soft treatment of schedule consistency. 

For a physical transition from node $i$ to node $j$ at stage $k$ the auxiliary speed $v_a^k$ determines the traversal time $\ell_{ij}/v_a^k$. We define the schedule-consistency residual as
\begin{align}
r_{a}^k(i,j;Y)
:=
\rb{\theta_{aj}-\theta_{ai}
-\frac{\ell_{ij}}{v_a^k}}^2,
\qquad Y=\cb{\theta,V},
\label{eq:schedule_consistency_residual}
\end{align}
where $V=\{v_a^k\}$. The quadratic penalty $r_{a}^k(i,j;Y)$ encourages agreement between the schedule and the implied traversal time. For terminal padding, we set $(\ell_{\Delta_a\Delta_a}=0)$; the repeated destination entries then yield zero residual and contribute no traversal cost.

% When an agent reaches its destination prior to stage \( K \), the corresponding subsequent speeds are set to zero.

\begin{remark}
The constraint~ \eqref{cons:global_avg_speed} act as a global surrogate for the path-dependent precedence constraint~\eqref{cons:precedence}. When $r_{a}^k(i,j;Y)$ is zero, these bounds are equivalent to travel-time feasibility constraints. Unlike \eqref{eq:precedence_constraint}, they are independent of the realized path and remain fixed throughout optimization, thereby eliminating explicit constraint enumeration.
\end{remark}

% From here onwards, we concatenate all the speeds $v_a^k$ and the schedule matrix $\theta$ into a single variable $Y$ as
% \[
%     Y = \rb{\theta, \cb{v_a^k : a \in \mc A_N, k=0,1,\dots,K}}
% \]

\begin{problem}
    \label{prob:MIRS_reformulation}
    Define $Y := \cb{\theta, V},$ where $V = \cb{v_a^k} \in \mb R^{N\times \rb{K+1}}$.
    The resulting reformulated problem is     
    \begin{align*}
        \min_{\eta, Y} \;\; \tilde D(\eta,Y) 
        &:= \sum_{a \in \mathcal{A}_N} \rho_a 
        \sum_{\gamma \in \mathcal{P}(s_a,\Delta_a)} 
        \eta_a(\gamma)\, \tilde d^a_Y(\gamma)
    \end{align*}
    subject to constraints: \eqref{cons:only_one_path},
    \eqref{cons:start_time},
    \eqref{cons:collision_avoidance},
    \eqref{cons:global_avg_speed} and the path cost $\tilde d^a_Y\rb{\gamma}, \ \forall \gamma \in \mc P\rb{s_a, \Delta_a}$ is given by adding stage-wise costs $\tilde d_{Y,k}^a\rb{\gamma_k, \gamma_{k+1}}, \ k=0,1,\dots,K,$ for $\alpha_i > 0, i=1,2,3,$ as
    \begin{eqnarray}    
\tilde d_{Y}^a(\gamma)=\sum_{k=0}^{K}\tilde d^i_{Y,k}\rb{\gamma_k, \gamma_{k+1}} :=
\;\sum_{k=0}^{K}
\alpha_1 \mathbf 1_{\{k=0\}}(\theta_{a\gamma_k}-t_a^0)^2 
\nonumber\\ + \frac{\alpha_2 \ell_{\gamma_k\gamma_{k+1}}}{v_a^k}
+
\alpha_3 r_{a}^k(\gamma_k, \gamma_{k+1},Y).
\label{eq:stage_cost_TAC}
\end{eqnarray}
\end{problem}

% % \begin{align*}
% % \pb 2:\quad 
% % \min_{\eta, Y} \;\; \tilde D(\eta,Y) 
% % &:= \sum_{a \in \mathcal{A}_N} \rho_a 
% % \sum_{\gamma \in \mathcal{P}(s_a,\Delta_a)} 
% % \eta_a(\gamma)\, \tilde d^a_Y(\gamma) \\
% % \text{subject to } & \quad 
%  \eqref{eq:only_one_path_constraint}, 
%  \eqref{eq:start_time_constraint},
% \eqref{eq:collision_constraint}, 
%  \eqref{eq:avg_speed_limit},
% \end{align*}
The first term in the stage-wise path cost penalizes deviations from the desired departure time at the start node. The second term captures traversal time and encourages minimum-time solutions by driving $v_a^k$ toward $v_a^{\max}$. The third term penalizes inconsistencies between the assigned schedule and traversal time, thereby enabling temporal adjustments to avoid conflicts. In particular, when simultaneous agent arrivals occur, this term reduces the speed for one of the agents, introducing the necessary time separation while maintaining feasibility. This formulation replaces combinatorial path enumeration with structured stage-wise optimization while retaining the mixed-integer coupling between routing, scheduling, and speed design.

\begin{remark} \label{eq:cost_generalization_remark}
Despite a specific cost model in Eq.~\eqref{eq:stage_cost_TAC}, our approach is general to any continuously differentiable $\tilde d^i_{Y,k}\rb{\gamma_k, \gamma_{k+1}}$ with respect to $Y.$
\end{remark}

\subsection{ Maximum-Entropy Principle based Regularization}

To obtain a tractable continuous relaxation of Problem~\eqref{prob:MIRS_reformulation}, we replace the binary routing variables \(\eta\) with probabilistic path associations. Specifically, for each agent \(a\in\mathcal A_N\), let
\begin{align}
\pi^a:\mathcal P(s_a,\Delta_a)\rightarrow [0,1] \ \mbox{with}\ \sum_{\gamma\in\mathcal P(s_a,\Delta_a)}
\pi^a(\gamma)=1
\label{eq:soft_path_associations}
\end{align}
denote a probability distribution over feasible paths.
Let $
\Pi=\{\pi^a\}_{a\in\mathcal A_N}
$
the collection of all path distributions. \begin{assump} 
\label{assump:agent_independence}
For fixed network parameters \(Y\), the path distributions of distinct agents are conditionally independent, i.e.,
\(
\Pi(\gamma^1,\ldots,\gamma^N)
=
\prod_{a\in\mathcal A_N}
\pi^a(\gamma^a).
\)
\end{assump} This assumption is reasonable, as will be shown later in the section -- all constraints can be expressed independently of the associations $\Pi$, and the interdependence among agents’ route choices is captured by a closed-form Gibbs distribution $\Pi_\beta$ defined in terms of network parameters \(Y\), along with constraints~\eqref{cons:collision_avoidance} also expressed in terms of these parameters.

We introduce an entropy-regularized free-energy functional based on the maximum entropy principle (MEP) \cite{jaynes2003probability,rose2002deterministic}:
\begin{align}
F_\beta(\Pi,Y)
:=
\tilde D(\Pi,Y)
-\frac{1}{\beta}H(\Pi),
\label{eq:free_energy_def}
\end{align}
where \(\tilde D(\Pi,Y)\) is the expected network cost given by,
\(
\tilde D(\Pi,Y)
:=
\sum_{a\in\mathcal A_N}
\rho_a
\mb {E}_{\gamma\sim \pi_a} 
\rcb{\tilde d_Y^a\rb{\gamma}}
% \sum_{\gamma\in\mathcal P(s_a,\Delta_a)}
% \pi^a(\gamma)\,
% \tilde d_Y^a(\gamma),
% \label{eq:expected_cost}
\)
and
\(H(\Pi)\) is the entropy functional over the space of distributions $\Pi$ given by,
\(
H(\Pi)
:=
-\sum_{a\in\mathcal A_N}
\rho_a
\mb E_{\gamma\sim\pi^a}\rcb{\log \pi^a(\gamma)}.
% \sum_{\gamma\in\mathcal P(s_a,\Delta_a)}
% \pi^a(\gamma)
% \log \pi^a(\gamma).
\)
$H\rb{\Pi}$ quantifies uncertainty in the path associations. $F_\beta\rb{\Pi,Y}$ is an approximation of the network cost in Problem~\ref{prob:MIRS_reformulation} at varying degrees of uncertainty determined by the tradeoff parameter \(\beta>0\).\footnote{The functional \(F_\beta\) is analogous to free energy in statistical physics, where \(\tilde D\) corresponds to internal energy, \(H\) to entropy, and \(1/\beta\) to temperature.}

% Replacing the binary variables \(\eta\) with continuous distributions \(\Pi\) transforms the original mixed discrete--continuous optimization problem into a continuous one, enabling gradient-based optimization. 
% The entropy term controls the concentration of these distributions: small values of \(\beta\) favor diffuse associations that encourage exploration of the path spaces \(\{\mathcal P(s_a,\Delta_a)\}_{a\in\mathcal A_N}\) and can reduce sensitivity to initialization. As \(\beta\) increases, cost minimization receives greater weight, encouraging concentration on lower-cost paths. Gradually increasing \(\beta\) therefore guides the optimization from exploratory associations toward near-deterministic path selections that approximate Problem~\eqref{prob:MIRS_reformulation}.
The annealing  parameter $\beta>0$ controls the balance between cost minimization and route exploration. For small values of \(\beta\), the entropy term dominates and $F_\beta\rb{\Pi,Y}$ is minimized when path associations become nearly uniform:
\(
\pi^a(\gamma)
\approx
{1}/{|\mathcal P(s_a,\Delta_a)|},
\
\forall \gamma\in\mathcal P(s_a,\Delta_a), \ \forall a \in \mc A_N.
\)
Conversely, as \(\beta\rightarrow\infty\), the expected cost dominates, yielding increasingly concentrated, near-deterministic path selections that recover the original routing problem. This motivates an annealing procedure in which a sequence
\(
0<\beta_1<\beta_2<\cdots <
\beta_n\rightarrow\infty,
\)
is employed to gradually transition from global exploration to local exploitation.

For fixed continuous variables \(Y\), minimizing \(F_\beta\) with respect to \(\Pi\) yields the Gibbs distribution
\begin{align}
\pi_\beta^a(\gamma;Y)
=
{
e^{-\beta \tilde d_Y^a(\gamma)}
}/{
\sum_{\gamma'\in\mathcal P(s_a,\Delta_a)}
e^{-\beta \tilde d_Y^a(\gamma')}
},
\label{eq:gibbs_path}
\end{align}
which eliminates the path distributions $\Pi$ in Eq.~\eqref{eq:free_energy_def} and yields the reduced free-energy functional
\begin{align}
\tilde F_\beta(Y)
=
-\frac{1}{\beta}
\sum_{a\in\mathcal A_N}
\rho_a
\log
\left(
\sum_{\gamma\in\mathcal P(s_a,\Delta_a)}
e^{-\beta \tilde d_Y^a(\gamma)}
\right).
\label{eq:reduced_free_energy}
\end{align}

Eq.~\eqref{eq:reduced_free_energy} provides a smooth approximation of the minimum path cost over exponentially many feasible paths. Small values of \(\beta\) assign comparable importance to multiple paths, while larger values increasingly emphasize low-cost paths, thereby implicitly encoding route selection through the continuous variables \(Y\). Consequently, we sequentially minimize \(\tilde F_{\beta_n}(Y)\) using the solution at \(\beta_{n-1}\) to initialize the optimization at \(\beta_n\).

Eliminating the discrete routing variables yields~\eqref{eq:reduced_free_energy}, but disjunctive collision avoidance and exponential path enumeration remain challenging. We address these through an MEP reformulation of Constraint~\eqref{cons:collision_avoidance} and dynamic programming for efficient free-energy and gradient evaluation.

\subsection{Annealing-Based Relaxation of Shared-Node Separation}

A key contribution of this work is an MEP-compatible homotopy reformulation of Constraint~\eqref{cons:collision_avoidance}.
Constraint~\eqref{cons:collision_avoidance} induces disconnected feasible regions in the schedule space, making it difficult to handle using gradient-based optimization. For two agents \(a_1,a_2\in\mathcal A_N\) sharing a node \(j\in\mathcal V\), define the collision-free schedule set
\begin{align*}
\mathcal S_{a_1,a_2}^j
:=
\left\{
(\theta_{a_1j},\theta_{a_2j})\in\mathbb R_+^2
:
|\theta_{a_1j}-\theta_{a_2j}|\ge\epsilon_j
\right\}.
\end{align*}
This set comprises two disconnected regions corresponding to the two possible traversal orders, separated by the forbidden band
\(
|\theta_{a_1j}-\theta_{a_2j}|<\epsilon_j
\),
as illustrated in Fig.~\ref{fig:conflict_and_path_constraints}b. Selecting among these regions across agent pairs and shared nodes introduces a combinatorial scheduling problem, commonly addressed using auxiliary binary variables and big-\(M\) formulations \cite{montoya2010mixed, CP_MILP_MAMP, jaitly2025milp}. However, these formulations often suffer from weak relaxations, numerical instability, and poor scalability.

We introduce a family of relaxed feasible sets,
\(
\mathcal S_{a_1,a_2}^j(\beta)
\supseteq
\mathcal S_{a_1,a_2}^j,
\ \beta>0,
\)
with the following properties:
\begin{enumerate}
    \item 
    \(\mathcal S_{a_1,a_2}^j(\beta)\) is path connected for every finite \(\beta>0\).

    \item
    \(
    \lim_{\beta\to 0}\mathcal S_{a_1,a_2}^j(\beta)
    =\mathbb R_+^2,
    \
    \lim_{\beta\to\infty}\mathcal S_{a_1,a_2}^j(\beta)
    =\mathcal S_{a_1,a_2}^j.
    \)

    \item 
    \(
    \beta_1\le\beta_2
    \implies
    \mathcal S_{a_1,a_2}^j(\beta_1)
    \supseteq
    \mathcal S_{a_1,a_2}^j(\beta_2).
    \)
\end{enumerate}
As \(\beta\to 0\), the relaxation admits all nonnegative schedule pairs, enabling unrestricted exploration. Increasing \(\beta\) contracts the feasible set while preserving continuous paths between the two traversal orders for every finite \(\beta\). As \(\beta\to\infty\), the set converges to the original disconnected collision-free region, recovering the required temporal separation.

For the results presented in this paper, we adopt the following realization of
\(\mathcal S_{a_1,a_2}^j(\beta):=\)
\(
\Big\{
(\theta_{a_1j},\theta_{a_2j})
\in
\mathbb R_+^2
:
\psi_{w_j(\beta),h_j(\beta)}
(\theta_{a_1j},\theta_{a_2j})
\ge0
\Big\},
\)
where, for some smoothing parameter $\gamma > 0,$
\begin{align*}
\psi_{w,h}(x,y)
:=
\frac{1}{\gamma}
\log
(
e^{\gamma\left(\frac{(x-y+\epsilon_j)^2}{2}-w^2\right)}
+
e^{\gamma\left(\frac{(x-y-\epsilon_j)^2}{2}-h^2\right)}
).
\end{align*}
The zero level set $\psi_{w,h}(x,y)=0$
defines a smooth closed curve in \(\mb R^2\). As \(\gamma\rightarrow\infty\), this curve converges to a rectangle centered at the origin whose sides are aligned with the directions \(x-y\) and \(x+y\). Finite values of \(\gamma\) therefore provide a smooth approximation of the rectangular boundary while preserving differentiability.

For each node \(j\), the functions \(w_j(\beta)\) and \(h_j(\beta)\) are chosen to be non-decreasing in \(\beta\), satisfying
\(
h_j\rb{\beta} \in \rb{0,\epsilon_j}, \
\lim_{\beta\rightarrow\infty}
h_j(\beta)
=
\epsilon_j, \
\lim_{\beta\rightarrow\infty}
w_j(\beta)
=
\infty.
\)
Consequently, as \(\beta\) increases, the relaxed region progressively excludes schedules satisfying
$
|\theta_{a_1j}-\theta_{a_2j}|
<
\epsilon_j,
$
thereby driving the solution toward conflict-free schedules. Importantly, this homotopy of feasible sets mirrors the entropy annealing process: low values of \(\beta\) permit exploratory scheduling decisions, while large values recover the original collision-avoidance constraints.

% Finally, we define the global feasible schedule set as the Cartesian product
% \begin{align}
% \mathcal S(\beta)
% =
% \prod_{(a_1,a_2,j)\in
% \mathcal A_N\times
% \mathcal A_N\times
% \mathcal V}
% \mathcal S_{a_1,a_2,j}(\beta).
% \label{eq:global_schedule_set}
% \end{align}
\begin{constraint}[$\beta$]
    \label{cons:collision_avoidance_beta}
    The schedule matrix $\theta$ must satisfy, \(\theta \in \mc S\rb{\beta} := \prod_{(a_1,a_2,j)\in
\mathcal A_N\times
\mathcal A_N\times
\mathcal V}
\mathcal S_{a_1,a_2,j}(\beta).\)
\end{constraint}

\subsection{Parametrized Bellman-type Recursive Equations}

We introduce the following structure on the set of path distributions $\pi^a$ over the space $\mathcal P(s_a, \Delta_a)$.

\begin{assump} \label{assump:markov}
We assume a Markovian structure on the probability distribution $\pi^a$ for fixed $Y$. If $\pi_k^a(\gamma_{k+1} \mid \gamma_0,\gamma_1,\dots,\gamma_k)$ represents the probability of transiting to node $\gamma_{k+1}$ given the path history $(\gamma_0,\gamma_1,\dots,\gamma_k)$, then
\(
\pi_k^a(\gamma_{k+1}\mid\gamma_0,\gamma_1,\dots,\gamma_k)
=
\pi_k^a(\gamma_{k+1}\mid\gamma_k).
\)
\end{assump}

Assumption \ref{assump:markov} yields the factorization
\(
\pi^a(\gamma)
=
\prod_{k=0}^K \pi_k^a(\gamma_{k+1}|\gamma_k), \gamma_0=s_a,\gamma_{K+1}=\Delta_a.
\label{eq:markov_property}
\)
Then the free energy in Eq.~\eqref{eq:free_energy_def} becomes, $ \bar F_\beta(\Pi,Y)=$
\begin{align}
&\sum_{a\in\mathcal A_N}\rho_a
\sum_{\gamma_1,\dots,\gamma_K}
\prod_{k=0}^K \pi_k^a(\gamma_{k+1}\mid\gamma_k)
\label{eq:free_energy_decomposed}\\
&\ \times
\left[
\sum_{k=0}^K \tilde d^a_{Y,k}(\gamma_k,\gamma_{k+1})
+
\frac{1}{\beta}\sum_{k=0}^K \log \pi_k^a(\gamma_{k+1}\mid\gamma_k)
\right].\nonumber
\end{align}
We define the parametrized state-value function as
\begin{definition}
Given network parameters $Y$, an agent $a \in \mc A_N$, and a node $\gamma_k \in \Gamma_k$ for all $k = 0,1,\dots,K+1$, with $\gamma_0 = s_a$ and $\gamma_{K+1} = \Delta_a$, we define the parameterized state-value function $J_k^a(\gamma_k)$ for $k=0,\dots,K$ as
\begin{align}
J_k^a(\gamma_k)
&:=
\sum_{\gamma_{k+1},\dots,\gamma_K}
\prod_{t=k}^K \pi_t^a(\gamma_{t+1}\mid\gamma_t)
\label{eq:value_function}
\\
&\quad \times
\left[
\sum_{t=k}^K \tilde d^a_{Y,t}(\gamma_t,\gamma_{t+1})
+
\frac{1}{\beta}\sum_{t=k}^K \log \pi_t^a(\gamma_{t+1}\mid\gamma_t)
\right].
\nonumber
\end{align}
\end{definition}
The parameterized value function quantifies the total free energy stored across all the paths starting from node $\gamma_k$ at stage $k$ and terminating at $\Delta_a$. Its dependence on the network parameters arises through the network cost functions $\tilde d^a_{Y,k}$. For notational simplicity, we omit the explicit dependence of $J_k^a$ on the parameters $Y$ unless otherwise stated. We now state the following proposition, which establishes an iterative formulation for computing the free energy and its higher-order derivatives with respect to parameters $Y.$
\begin{proposition}
The function $J_k^a$ satisfies the Bellman recursion
\(
J_k^a(\gamma_k)
=
\sum_{\gamma_{k+1}} \pi_k^a(\gamma_{k+1}|\gamma_k)
\Big[
\bar d_k^a(\gamma_k,\gamma_{k+1})
+
J_{k+1}^a(\gamma_{k+1})
\Big], \\
\text{where } \ \bar d_k^a(\gamma_k,\gamma_{k+1})
=
\tilde d^a_{Y,k}(\gamma_k,\gamma_{k+1})
+
\frac{1}{\beta}\log \pi_k^a(\gamma_{k+1}\mid\gamma_k),
\)
and $J_{K+1}^a \equiv 0$.
\end{proposition}
% \begin{proof}
%     See Appendix.
% \end{proof}
Since the principle of optimality holds under assumption \ref{assump:agent_independence} for each agent and each $Y$, the optimal $J_{k}^{a,*}$ satisfies $\frac{\partial J_k^{a,*}\rb{\gamma_k}}{\partial \pi^a_k\rb{\gamma_{k+1}'|\gamma_k}} = 0, \ \forall \gamma_{k+1}' \in \Gamma_{k+1}, \ \forall a, \forall k.$ This results into the following reduced Gibbs distribution form as an optimal set of probability associations $\Pi_\beta^*,$
\begin{equation}
\pi_k^{a,*}(\gamma_{k+1}|\gamma_k)
=
{
e^{-\beta Q_k^a(\gamma_k,\gamma_{k+1})}
}/{
\sum_{\gamma'_{k+1}}
e^{-\beta Q_k^a(\gamma_k,\gamma'_{k+1})}
},
\label{eq:Gibbs_distribution_DP}
\end{equation} where parameterized State-action function is given by 
\begin{align}
Q_k^a(\gamma_k,\gamma_{k+1})
=
\tilde d^a_{Y,k}(\gamma_k,\gamma_{k+1})
+
J_{k+1}^a(\gamma_{k+1}).
\label{eq:state_action_value}
\end{align}
Substituting Eqs.~\eqref{eq:Gibbs_distribution_DP}–\eqref{eq:state_action_value} into Eq.~\eqref{eq:value_function}, we obtain the following iterative relation for the optimal state-value function
\begin{align}
J_k^{a,*}(\gamma_k)
=
-\frac{1}{\beta}
\log
\sum_{\gamma_{k+1}}
\exp\left(-\beta Q_k^a(\gamma_k,\gamma_{k+1})\right).
\label{eq:optimal_state_value_function}
\end{align}
Further differentiating the Eq~\eqref{eq:optimal_state_value_function} with respect to $Y$ and using the Gibbs distribution from Eq~\eqref{eq:Gibbs_distribution_DP} we obtain the following iterative equation for the gradients of value function,
\begin{align}
\nabla_Y J_k^{a,*}(\gamma_k)
&=
\sum_{\gamma_{k+1}}
\pi_k^{a,*}(\gamma_{k+1}\mid\gamma_k)
\label{eq:gradient_optimal_value_function}\\
&\quad \times
\left[
\nabla_Y \tilde d_{Y,k}^a(\gamma_k,\gamma_{k+1})
+
\nabla_Y J_{k+1}^{a,*}(\gamma_{k+1})
\right].\nonumber
\end{align}
Consequently, the optimal free energy of the network $\bar F^*_\beta\rb{Y}$ and its gradient with respect to network parameters are given by 
\begin{align}
\bar F_\beta^*(Y)
& =
\sum_{a\in\mathcal A_N}\rho_a J_0^{a,*}(s_a), \\
\nabla_Y \bar F_\beta^*(Y)
& =
\sum_{a\in\mathcal A_N}\rho_a \nabla_Y J_0^{a,*}(s_a).
\end{align}
Similarly, higher-order derivatives of the free energy with respect to $Y$ can be obtained through iterative relations involving the Hessians of the value function. This facilitates the use of gradient- and Hessian-based nonlinear programming methods to solve for optimal ${Y}$ via minimization of $\bar F^*_\beta\rb Y$ and the corresponding optimal $\Pi$ is recovered via Eq.~\eqref{eq:Gibbs_distribution_DP}--\eqref{eq:state_action_value}. 

We recollect the MEP based setup in this section and formalize the reduced optimization problem as~\eqref{prob:reduced_mep_problem} below:

\begin{problem}[$\beta$]
\label{prob:reduced_mep_problem}
We summarize the reduced problem as:
\(
\min_{Y=\{\theta,V\}}
\ \bar F_\beta^*(Y), \ 
\text{subject to} \
 \eqref{cons:start_time},\
\eqref{cons:global_avg_speed},\
\eqref{cons:collision_avoidance_beta}
\)
\end{problem}

Algorithm~\ref{alg:mep_cbf_p3beta} solves the MEP-relaxed problem using deterministic annealing~\cite{rose2002deterministic}, which progressively increases the inverse-temperature parameter $\beta$ to transition from entropy-driven exploration to concentrated route selection. 
% At small $\beta$, the entropy contribution encourages exploration of alternative routes; as $\beta$ increases, its relative influence diminishes, favoring routes with lower jointly optimized costs. 
Starting from $Y_0$ and $\beta_0=\beta_{\min}$, each stage solves Problem~\ref{prob:reduced_mep_problem} at $\beta_k$ using the CBF-based solver with convergence tolerance $\epsilon$ and iteration limit $i_{\max}$. The resulting solution initializes the next stage, with $\beta_{k+1}=\rho\beta_k$ for $\rho>1$, while scheduling and speed variables are jointly updated. The procedure terminates when $\beta_k>\beta_{\max}$ and returns the solution from the last completed stage.

\begin{algorithm}[tbhp!]
\caption{MEP-CBF}
\label{alg:mep_cbf_p3beta}
\begin{algorithmic}[1]
\Require $Y_0$, $0<\beta_{\min}\leq\beta_{\max}$,
$\rho>1$, tolerance $\epsilon$, iteration limit $i_{\max}$
\State $n\gets0$, $\beta_0\gets\beta_{\min}$, $Y^{\rb{0}}_{\beta_0}\gets Y_0$
\While{$\beta_n \leq \beta_{\max}$}
    \State $Y_{\beta_n}^*\gets
    \operatorname{Solve}\!\left(
    \text{\ref{prob:reduced_mep_problem}},
    \beta_n,Y_{\beta_n}^{\rb 0},\epsilon,i_{\max}\right)$
    \State Compute $\Pi^*_{\beta_n}$ using \eqref{eq:Gibbs_distribution_DP}, \eqref{eq:state_action_value} at $Y=Y_{\beta_n}^*$
    \State If $\beta_n = \beta_{\max}$ \Return $Y_{\beta_n}^*, \ \Pi^*_{\beta_n}$.
    \State $\beta_{n+1}\gets \rho\beta_n$, $Y_{\beta_{n+1}}^{\rb 0} \gets Y_{\beta_n}^*$, $n\gets n+1$.
\EndWhile
\end{algorithmic}
\end{algorithm}

\subsection{Absolute Agent-Node Probability Associations}

Constraint~\eqref{cons:collision_avoidance_beta} imposes up to
$\binom{N}{2}$ pairwise separation requirements at each node
$j\in\mathcal V$. However, if only a fraction
$\alpha_j^{\mathrm{visit}}(Y)$ of the agents visit node~$j$, only
$\binom{\alpha_j^{\mathrm{visit}}(Y)N}{2}$ constraints are needed.
This motivates pruning interactions between agents unlikely to visit
the same node.

Let $\chi_{aj}\in\{0,1\}$ indicate whether agent~$a$ visits node~$j$.
Within the MEP framework, we extend this notation to the visiting
probability $\chi_{aj}^{\Pi}\in[0,1]$ induced by path associations
$\Pi$. These probabilities can be evaluated without enumerating paths,
using the following backward recursion.

\begin{lemma}
\label{lemma:visiting_probability_theorem}
Given path associations $\Pi$ defined by
\eqref{eq:soft_path_associations} and satisfying
Assumptions~\ref{assump:agent_independence} and~\ref{assump:markov},
the visiting probability is
\[
    \chi_{aj}^{\Pi}=1-H_{aj}^{0}(s_a),
\]
where, for $k=K-1,\ldots,0$,
\begin{align*}
H_{aj}^{k}(\gamma_k)
& =
\sum_{\gamma_{k+1}\neq j}
\pi_k^a(\gamma_{k+1}\mid\gamma_k)
H_{aj}^{k+1}(\gamma_{k+1}),
\\
H_{aj}^{K}(\gamma_K) & =\mathbf 1\{\gamma_K\neq j\}.
\end{align*}
\end{lemma}

The proof is provided in Appendix~\ref{app:pruning_theorem}.
Under agent independence,
$\chi_{a_1j}^{\Pi}\chi_{a_2j}^{\Pi}$ is the probability that both
agents visit node~$j$. We use this quantity to retain relevant
interactions.

\begin{constraint}[$\beta,\Pi^*$]
\label{cons:collision_avoidance_beta_pruned}
Given pruning path associations $\Pi^*$ and threshold $\delta>0$, the reduced
collision-avoidance set is
\[
\widetilde{\mathcal S}_{\delta}(\beta,\Pi^*)
=
\prod_{\substack{
j\in\mathcal V,\;a_1<a_2\\
\chi_{a_1j}^{\Pi^*}\chi_{a_2j}^{\Pi^*}>\delta
}}
\mathcal S_{a_1,a_2,j}(\beta).
\]
\end{constraint}

Interactions with joint visiting probabilities at or below $\delta$
are omitted, yielding the following problem.

\begin{problem}[$\beta,\Pi^*$]
\label{prob:reduced_mep_problem_pruned}
\(
\min_{Y=\{\theta,V\}}\bar F_\beta(Y)\)
\quad\text{subject to}\quad
$\eqref{cons:start_time},\;
\eqref{cons:global_avg_speed},\;
\eqref{cons:collision_avoidance_beta_pruned}$.
\end{problem}

Based on Problem~\ref{prob:reduced_mep_problem_pruned}, we propose Algorithm~\ref{alg:mep_cbf_p4beta_Pi}, a modified version of Algorithm~\ref{alg:mep_cbf_p3beta} that uses the optimal path associations \(\Pi_{\beta_k}^*\) obtained at each annealing stage to prune interactions in the subsequent stage. The initial pruning policy \(\Pi_{\beta_0}^{\mathrm{prune}}\) is computed at \(Y_0\) using~\eqref{eq:Gibbs_distribution_DP} and~\eqref{eq:state_action_value}. At each \(\beta_k\), Lemma~\ref{lemma:visiting_probability_theorem} provides the node-visiting probabilities used to construct \(\widetilde{\mathcal S}_{\delta}(\beta_k,\Pi_{\beta_k}^{\mathrm{prune}})\), retaining only agent pairs whose joint visiting probability exceeds \(\delta\). We then solve the reduced problem with this pruning policy held fixed and recover the updated path associations \(\Pi_{\beta_k}^*\). The solution \(Y_{\beta_k}^*\) initializes the next annealing stage, while \(\Pi_{\beta_k}^*\) determines its retained interactions. Thus, the algorithm preserves the original annealing procedure while reducing the collision-avoidance constraints according to the evolving routing policies.

In the next section, we discuss how we solve Problems~\ref{prob:reduced_mep_problem_pruned} using a Control Barrier Functions-Control Lyapunov Functions based approach. 

\begin{algorithm}[t]
\caption{MEP-CBF-P}
\label{alg:mep_cbf_p4beta_Pi}
\begin{algorithmic}[1]
\Require $Y_0$, $0<\beta_{\min}\leq\beta_{\max}$,
$\rho>1$, pruning threshold $\delta>0$,
tolerance $\epsilon$, iteration limit $i_{\max}$
\State $k\gets0$, $\beta_0\gets\beta_{\min}$,
$Y_{\beta_0}^{(0)}\gets Y_0$
\State Compute $\Pi_{\beta_0}^{\mathrm{prune}}$ using \eqref{eq:Gibbs_distribution_DP}, \eqref{eq:state_action_value} at $Y=Y_0$
\While{$\beta_k < \beta_{\max}$}
    \State Compute $\chi_{aj}^{\Pi_{\beta_k}^{\mathrm{prune}}}$
    (Lemma~\ref{lemma:visiting_probability_theorem}), form
    $\widetilde{\mathcal S}_{\delta}
    (\beta_k,\Pi_{\beta_k}^{\mathrm{prune}})$
    \State $Y^*_{\beta_k} \gets\operatorname{Solve}\rb{\text{\ref{prob:reduced_mep_problem_pruned}}, \beta_k, \Pi^{\text prune}_{\beta_k}, Y_{\beta_k}^{\rb 0}, \epsilon, i_{\max}}$ 
    \State Compute $\Pi^*_{\beta_k}$ using \eqref{eq:Gibbs_distribution_DP}, \eqref{eq:state_action_value} at $Y=Y_{\beta_k}^*$
    \State If $\beta_k = \beta_{\max}$ \Return $Y_{\beta_k}^*, \ \Pi^*_{\beta_k}$.
    \State $\beta_{k+1}\gets\rho\beta_k$
    \State $Y_{\beta_{k+1}}^{(0)}\gets Y_{\beta_k}^*$,
    $\Pi_{\beta_{k+1}}^{\mathrm{prune}}\gets\Pi_{\beta_k}^*$, $k\gets k+1$
\EndWhile
\end{algorithmic}
\end{algorithm}

%%%%%%%%%%%%%%%%%%%%%%%%%%%%%
%%%%%%%%%%%%%%%%%%%%%%%%%%%%%
%%%%%%%%%%%%%%%%%%%%%%%%
%%%%%%%%%%%%%%%%%%%%%%%%%%%%%%

\section{Control Barrier Function Based Optimization}
\label{sec:cbf_based_approach}
The control-theoretic framework of~\cite{our_cbf_bayati2025control} solves constrained nonlinear optimization problems by treating the decision variables as the state of a dynamical system. 
Starting from a feasible point, a quadratic program (QP) computes a control input that balances a relaxed control Lyapunov function (CLF) condition promoting objective descent with control barrier function (CBF) conditions preserving feasibility. 
Under the assumptions of~\cite[Theorem~1]{our_cbf_bayati2025control}, the resulting trajectories converge asymptotically to a KKT point. We instantiate this framework for Problem~\eqref{prob:reduced_mep_problem_pruned} below, ensuring objective non-negativity and either coercivity or boundedness of the feasible domain.

\subsubsection*{\bf Non-negativity of the Objective}
To ensure nonnegativity used in the control Lyapunov condition, we define
\begin{equation}
    G_\beta(Y)
:=
\bar F^*_\beta(Y)
+\frac{1}{\beta}\sum_{a=1}^N\rho_a\log G^a
\ge0,
\end{equation}
where \(G^a:=|\mathcal P(s_a,\Delta_a)|\) is computed by backward path counting from the terminal stage \(K\) to stage \(0\), recursively summing feasible paths from each $\gamma_k \in \Gamma_k$ to \(\Delta_a\). Note, since \(\log G^a\) grows linearly, $G_\beta\rb Y$ remains numerically stable. 
% For fixed \(\beta\), this constant shift preserves the objective's gradients and minimizers.

\subsubsection{Control Barrier Functions}
The control barrier functions for our setting are defined by collecting the constraints~\eqref{cons:start_time}, \eqref{cons:global_avg_speed} and \eqref{cons:collision_avoidance_beta_pruned}. Define the functions $\Psi_i\rb{Y},\, i=1,2,3,$
\begin{align*}
    \Psi_1\rb{Y} & := \rcb{\theta_{a,s_a} - t^0_a}_{a\in \mc A_N}, \\
    \Psi_2\rb{Y} & := \rcb{\rb{v_a^k - v_1^a}\rb{v_2^k - v_a^k}}_{\rb{a,k}\in \mc A_N \times \cb{0,1,\dots,K}}, \\
    \Psi_3^{\beta,\Pi^*}\rb{Y} & := \rcb{\psi_{w_j\rb\beta, h_j\rb\beta}\rb{\theta_{a_1j}, \theta_{a_2j}}}_{\substack{
j\in\mathcal V,\;a_1<a_2\\
\chi_{a_1j}^{\Pi^*}\chi_{a_2j}^{\Pi^*}>\delta
}}.
\end{align*}
Then, the feasible set for $Y$ is given by
\(
    S_1^{\beta,\Pi^*} := \cb{Y \mid \Psi_i\rb{Y} \geq 0, i =1,2, \Psi_3^\beta\rb Y \geq 0.}.
\)
The above set in the CBF-CLF literature is also referred to as a \textit{safe set}. 

The above safe-set construction applies to Problem~\ref{prob:reduced_mep_problem_pruned}, retaining collision-avoidance constraints only for agent pairs satisfying \(\chi_{a_1j}^{\Pi^*}\chi_{a_2j}^{\Pi^*}>\delta\). Retaining all pairs at every node, irrespective of their joint visiting probabilities, recovers the safe set for Problem~\ref{prob:reduced_mep_problem}.

\begin{problem}[\(\beta,\Pi^*\)]
    \label{prob:reduced_mep_cbf_problem_pruned}
    We then tweak the Problem~\eqref{prob:reduced_mep_problem_pruned} equivalently as:
\(
    \min_{Y \in \mc S_1^{\beta,\Pi^*}} G_\beta\rb{Y}.
\)
\end{problem}

\subsubsection*{\bf CBF-CLF Instantiation:}
We solve the Problem~\eqref{prob:reduced_mep_cbf_problem_pruned} at each $\beta$ by instantiating it as the dynamical system
\begin{align}
\dot{Y} = U \in \mb R^{N\times M}\times \mb R^{N\times K}, \quad Y^{\rb{0}} = \rb{\theta_\beta^{\rb{0}}, _\beta^{\rb 0}} \label{eq:cbf_clf_dynamics}
\end{align}
where the objective of the control action $U$ steers the system state from an initial state $Y^{\rb 0}_\beta = \rb{\theta_\beta^{\rb{0}},C_\beta^{\rb{0}}}$ to a final state $Y^{*}_{\beta} = \rb{\theta_\beta^*,V_\beta^*}$. We know that such a control can be obtained by using the feedback law given by the following QP:
\begin{subequations}    
\label{eq:mirs_control_qp}
\begin{align}
    \rb{U_\beta\rb{Y},\delta} & = \arg\min_{\rb{U,\delta}} \frac{1}{2} \norm{U}^2 + p \delta^2, \ p > 0 \\ 
    \textrm{s.t.} \quad & 
    % \sum_{i=1}^N\sum_{j=1}^M
    \nabla_{Y} G_\beta \cdot U
    % + \sum_{i=1}^N \rb{\nabla_{c_i} G_\beta} U_{i(M+1)} 
    \leq  -\lambda_0 G_\beta\rb{Y} + \delta \\ 
    & \nabla_Y \Psi_i\rb{Y} \cdot U \geq -\lambda_i \Psi_i\rb{Y}, \ i=1,2. \\
    & \nabla_Y \Psi_3^{\beta,\Pi^*}\rb{Y} \cdot U \geq -\lambda_3 \Psi_3^{\beta,\Pi^*} \rb Y
\end{align}
\end{subequations}
where $\lambda_i \geq 0, \ \forall i$ and the gradients $\nabla_Y G_\beta = \nabla_Y F_\beta$ are easily obtained by the set of iterative equations presented in the previous section.

\subsubsection*{\bf Coercivity or Boundedness}

To establish convergence to a KKT point of Problem~\eqref{prob:reduced_mep_cbf_problem_pruned} along trajectories~\eqref{eq:cbf_clf_dynamics} under control law~\eqref{eq:mirs_control_qp}, we require either coercivity of $\bar G_\beta$, i.e., $\bar G_\beta(Y)\to\infty$ as $\|Y\|\to\infty$, or boundedness of the feasible set $S_1(\beta)$ \cite{our_cbf_bayati2025control}. The transition cost model $\tilde d_Y^a(\gamma)$ in Problem~\eqref{prob:MIRS_reformulation} yields a coercive free energy. For numerical implementation, we additionally impose uniform upper bounds on scheduling and speed variables, which, together with their existing lower bounds, ensure a bounded feasible set.

\subsubsection*{\bf Constraint Regularity}
The CBF--CLF framework requires linear independence of all equality and active inequality constraint gradients in \eqref{eq:mirs_control_qp} with respect to \(Y\) \cite{our_cbf_bayati2025control}. In our setting, these gradients are independent except when two distinct agents share a start node \(s_{a_1}=s_{a_2}=j\) and satisfy \(|t_{a_1}^0-t_{a_2}^0|=\epsilon_j\). The active collision-avoidance constraint then has a gradient linearly dependent on those of the prescribed start-time constraints. We exclude this degeneracy by assuming
\(
|t_{a_1}^0-t_{a_2}^0|>\epsilon_j,
\
\forall\,a_1\ne a_2 \text{ with } s_{a_1}=s_{a_2}=j.
\)

\subsubsection*{\bf Asymptotic Stability of the Safe Set} 
As \(\beta_n\) increases, the safe set \(\mathcal S_1(\beta_n)\) contracts, so \(Y_{\beta_n}^{(0)}=Y_{\beta_{n-1}}^*\) may lie outside it. Since \(\nabla\Psi_i(Y)\) is nonzero on the boundary, \cite[Theorem~2]{8796030} establishes forward invariance and asymptotic stability, provided the remaining CBF hypotheses hold and the admissible controller is Lipschitz continuous. Under these conditions, trajectories of \eqref{eq:cbf_clf_dynamics} governed by \eqref{eq:mirs_control_qp} approach \(\mathcal S_1(\beta_n)\) from initializations within its domain of attraction, restoring feasibility asymptotically at each annealing step.

\section{EXPERIMENTAL RESULTS AND DISCUSSION}
\label{sec:simulations_and_results}

This section evaluates the effect of joint route and schedule
optimization on fleet travel time, computational cost, and constraint
satisfaction across a range of fleet and network sizes. We compare
the proposed MIRS framework with prioritized scheduling on fixed
shortest paths to quantify the benefit of jointly selecting routes
and passage orders at shared waypoints. To assess solver performance,
we compare CBF--CLF and SLSQP under the same maximum-entropy
formulation, using the stage-wise speed reformulation and Bellman-type
recursions in both methods. Additional experiments examine the
evolution of route probabilities during deterministic annealing, the
effect of conflict relaxation constraints on passage order, and the computational
savings from visitation-based pruning. For each scenario, we
evaluate the original corridor travel-time bounds and shared-waypoint
separation constraints, including interactions omitted during pruning.

\subsection{Experimental Setup}
\label{subsec:experimental_setup}

\paragraph{Networks and agents.}
We evaluated 15 configurations ranging from \(2\) UAVs on \(3\)
waypoints to \(22\) UAVs on \(40\) waypoints. For each configuration
\((N,M)\), we generated ten random instances and evaluated all four
methods on the same instances, giving 150 instances and 600 solver
runs. We sampled the \(M\) waypoints uniformly in a planar domain,
connected neighboring waypoints, linked disconnected components, and
added local corridors to provide alternative routes. Each corridor
was bidirectional, with length equal to the Euclidean distance
between its endpoints. For each UAV, we sampled distinct origin and
destination waypoints and a pair of speed bounds. All instances
required a minimum separation of \(\epsilon_j=5\,\mathrm{s}\) between
UAVs visiting the same waypoint. UAVs sharing an origin were released
at \(5\,\mathrm{s}\) intervals. We report problem size as
\(P=NM\bar{m}_{N,M}\), where \(\bar{m}_{N,M}\) is the mean edge count
across the ten instances.

\paragraph{Annealing and pruning.}
The MEP methods increased the inverse temperature \(\beta\)
geometrically from \(10^{-6}\) to \(1\), using the solution at each
stage to initialize the next. At each pruning step, MEP-CBF-P used
the preceding stage's routing policy to estimate the probability
\(\chi_{aj}\) that UAV \(a\) would visit waypoint \(j\). It retained
the separation constraint for UAVs \(a_1\) and \(a_2\) at \(j\) when
\(\chi_{a_1j}\chi_{a_2j}>\delta\). We used the same pruning threshold,
\(\delta=10^{-4}\), for all 150 instances.

\paragraph{Computing resources and evaluation.}
We ran the simulations on the \texttt{IllinoisComputes} partition
using Slurm. Each array task requested four CPUs and \(16\,\mathrm{GiB}\)
of memory on one node, with a wall-time limit of \(30\)~h \(15\)~min.
For each returned solution, we recorded solver runtime and total UAV
travel time from release to destination. We evaluated the original
\(5\,\mathrm{s}\) separation requirement for every UAV pair visiting
the same waypoint, including pairs omitted during pruning, and checked
the traversal-time bounds on every selected corridor. Configuration
means include only instances for which the corresponding method
returned a solution.

\subsection{End-to-end comparison}

\begin{figure}[t]
    \centering
    \includegraphics[width=0.99\linewidth]{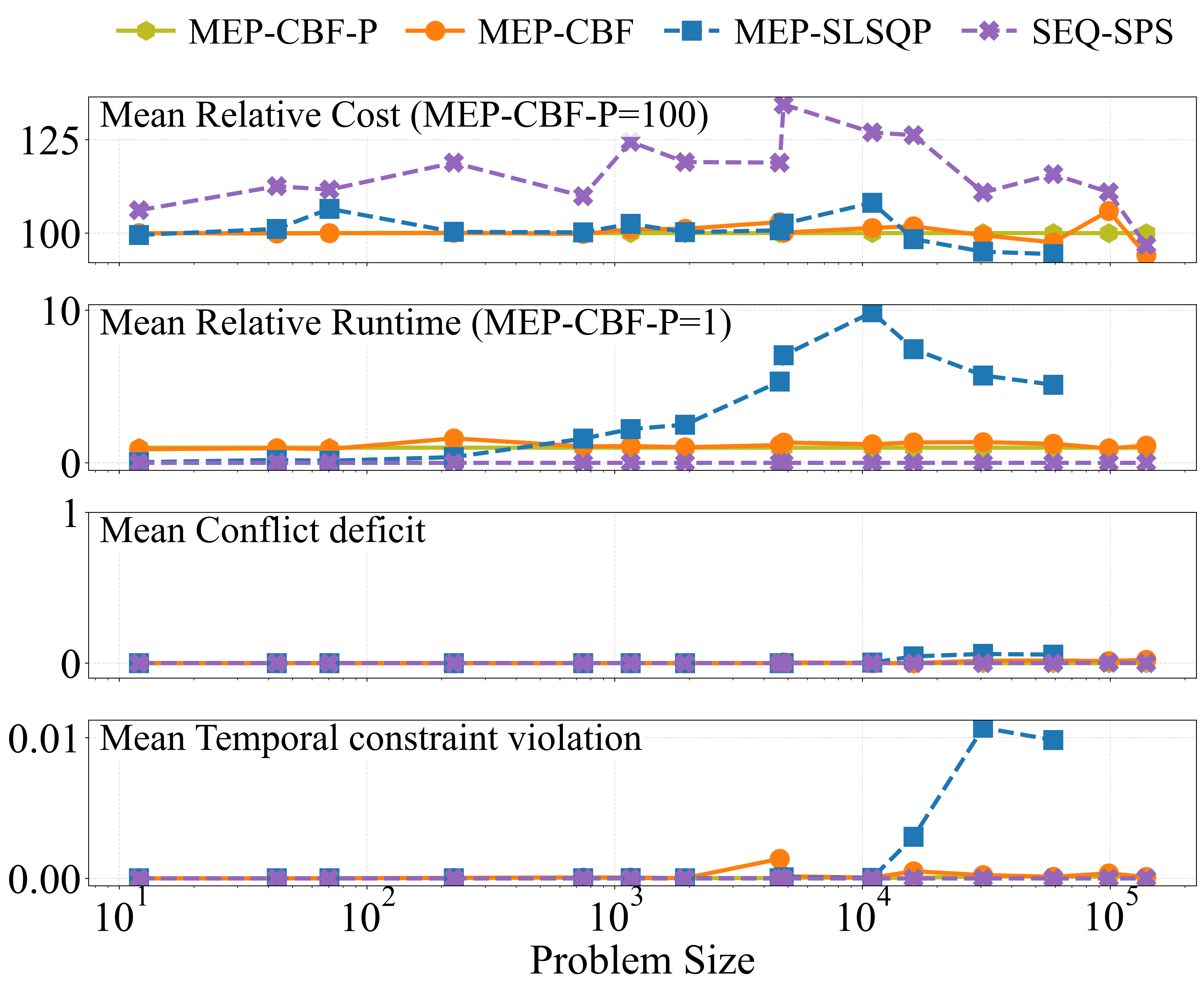}
    \caption{Performance across problem sizes \(P\) on a logarithmic scale.
From top to bottom, the panels show total fleet travel time and solver
runtime relative to MEP-CBF-P (reference values \(100\) and \(1\),
respectively), mean waypoint separation deficit, and mean corridor
travel-time violation. The separation deficit is
\(\max\{0,1-\Delta t/\epsilon_j\}\) for a pair of UAVs arriving
\(\Delta t\) apart at waypoint \(j\). For each selected route, we sum
the distance of each corridor traversal time from its admissible
interval, normalized by the interval width. The bottom panel reports
the mean of the largest such route sum in each instance. Missing
MEP-SLSQP points indicate that the solver returned no solution.}
    \label{fig:method_comparison_metrics}
\end{figure}

We compare MEP-CBF (Algorithm~\ref{alg:mep_cbf_p3beta}), its pruning-enabled variant MEP-CBF-P (Algorithm~\ref{alg:mep_cbf_p4beta_Pi}), Sequential Least Squares Programming within the MEP framework (MEP-SLSQP), and sequential shortest-path planning and scheduling (SEQ-SPS). The results are shown in Figure~\ref{fig:method_comparison_metrics}. MEP-SLSQP replaces the CBF-based solver in Algorithm~\ref{alg:mep_cbf_p3beta} with SciPy's SLSQP optimizer, which uses local quadratic subproblems with linearized constraints~\cite{boggs1995sequential} to solve Problem~\ref{prob:reduced_mep_problem} at each \(\beta\). SEQ-SPS combines prioritized planning~\cite{7138650} with fixed-path temporal coordination~\cite{RMTRUCK,9026256}: agents follow physical shortest paths and are scheduled in priority order, with subsequent schedules adjusted to avoid conflicts. Comparing MEP-CBF with MEP-SLSQP isolates the effect of the optimization method, while comparison with MEP-CBF-P assesses the benefit of pruning. SEQ-SPS provides a baseline for evaluating the cost performance of joint routing and scheduling against fixed paths and priorities based planning, which can cause cascading delays.

MEP-CBF and MEP-CBF-P achieve comparable costs across most problem sizes, indicating that pruning largely preserves solution quality. Relative to SEQ-SPS, both methods generally reduce total travel time by approximately $6\%$--$26\%$. These results demonstrate the benefit of exploring joint routing and scheduling decisions instead of fixing paths and priorities. MEP-SLSQP produces similar or higher costs in smaller and intermediate problems, but its lower reported costs in several larger instances coincide with nonzero constraint violations and must therefore be interpreted alongside feasibility.

The runtime advantage of the CBF-based methods over MEP-SLSQP becomes more pronounced as problem size increases. MEP-SLSQP is faster on the smallest problems but requires up to approximately \(10\times\) the MEP-CBF-P runtime and returns no results for the two largest configurations. MEP-CBF-P generally reduces runtime relative to MEP-CBF while maintaining comparable costs. SEQ-SPS remains the fastest method owing to its restricted decision space. The additional computation in the CBF-based methods enables broader exploration and generally lower-cost solutions, while their runtime relative to SEQ-SPS remains approximately stable across the evaluated problem sizes.

SEQ-SPS exhibits zero conflict deficit and time-precendence constraint violation throughout. Both CBF-based methods maintain zero or near-zero residuals, with small deviations in larger instances. In contrast, MEP-SLSQP exhibits increasing residuals in its largest reported problems, with mean conflict deficits of approximately $0.05$--$0.06$ and time-precedence violations approaching $0.01$. The small residuals in the CBF-based methods motivate further treatment of numerical discretization and schedule consistency, together with validation of interactions omitted by pruning. Overall, MEP-CBF-P offers computational savings while largely retaining the cost and feasibility of MEP-CBF.

\subsection{Efficient and Flexible Solutions}

\begin{figure*}[t]
    \centering
    \includegraphics[width=0.99\linewidth]{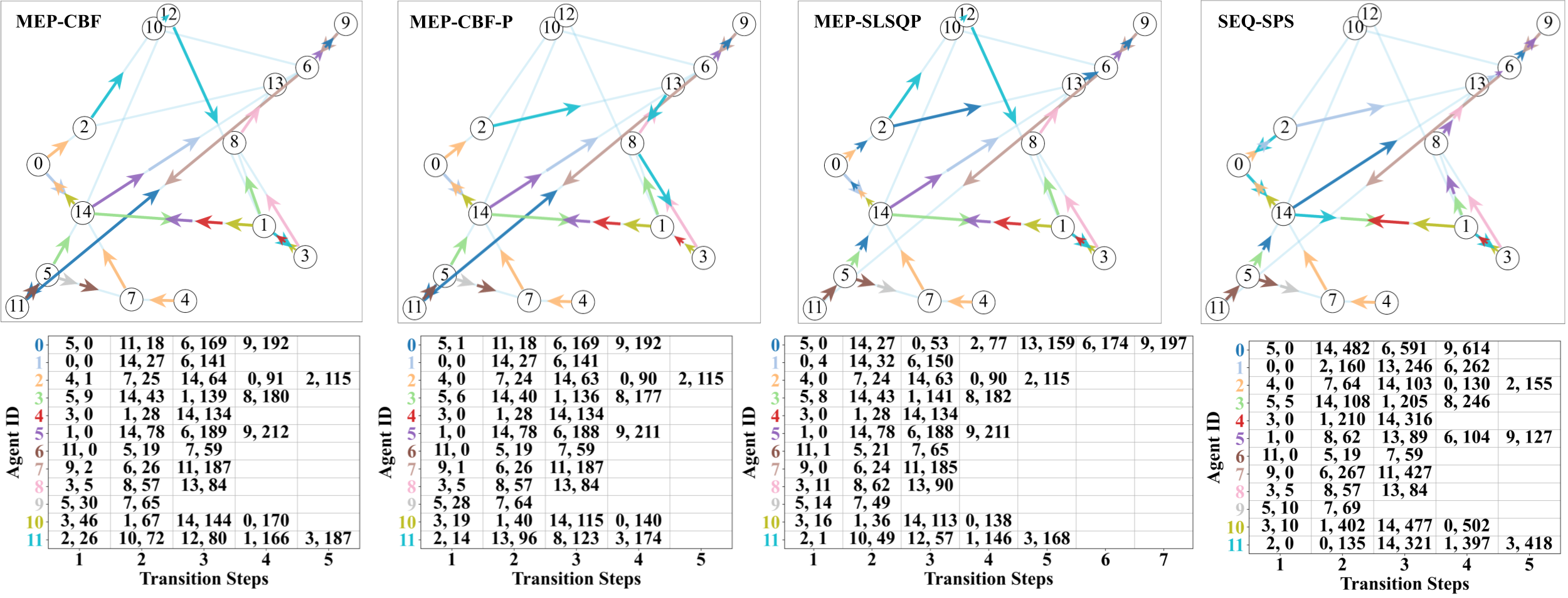}
    \caption{Routing and scheduling solutions for $12$ agents on a network of $15$ waypoints using, from left to right, MEP-CBF, MEP-CBF-P, MEP-SLSQP, and SEQ-SPS. Top: selected routes, with numbered circles denoting waypoints, pale edges showing network connectivity, and colored arrows indicating agent routes and travel directions. Bottom: corresponding schedules, where rows identify agents, columns indicate successive route positions, and each entry gives a (waypoint, arrival time in seconds) pair. Agent colors are consistent across all panels. Arrival times describe the resulting schedules, not solver runtimes.}
    \label{fig:schedule_route_charts_comparison}
\end{figure*}

Figure~\ref{fig:schedule_route_charts_comparison} illustrates the benefits of jointly optimizing spatial and temporal decisions on a specific scenario involving $12$ agents on $15$ waypoints. Although SEQ-SPS assigns individually shortest paths, coordination with previously scheduled agents can substantially delay completion. For example, agent $a_0$ follows $5\rightarrow14\rightarrow6\rightarrow9$ and finishes at $614\text{ s}$ under SEQ-SPS. Both MEP-CBF and MEP-CBF-P instead select $5\rightarrow11\rightarrow6\rightarrow9$ and finish at $192\text{ s}$, while MEP-SLSQP selects $5\rightarrow14\rightarrow0\rightarrow2\rightarrow13\rightarrow6\rightarrow9$ and finishes at $197\text{ s}$. Thus, physically shorter paths need not yield shorter travel times under scheduling constraints.

Joint optimization improves collective performance without necessarily making every agent faster. Agent $a_5$ finishes earlier under SEQ-SPS ($127\text{ s}$) than under the MEP-based methods ($211$--$212\text{ s}$), but agents $a_{10}$ and $a_{11}$ incur much greater delays under SEQ-SPS, finishing at $502\text{ s}$ and $418\text{ s}$, respectively. MEP-CBF reduces these times to $170\text{ s}$ and $187\text{ s}$, while MEP-CBF-P further reduces them to $140\text{ s}$ and $174\text{ s}$. For $a_{11}$, pruning also produces a different route: $2\rightarrow13\rightarrow8\rightarrow3$ instead of $2\rightarrow10\rightarrow12\rightarrow1\rightarrow3$. This illustrates that pruning can alter the resulting route--schedule configuration while retaining comparable overall performance.

All three MEP-based methods reduce the sum of agents' scheduled completion times from $3279\text{ s}$ under SEQ-SPS to $1726\text{ s}$, $1678\text{ s}$, and $1684\text{ s}$ under MEP-CBF, MEP-CBF-P, and MEP-SLSQP, respectively, corresponding to reductions of approximately $47\%$--$49\%$. Their comparable costs illustrate the benefit of the shared joint routing and scheduling formulation, while the preceding runtime comparisons establish the computational advantages of CBF-based optimization and pruning.

\subsection{Effect of Consistency Residual on Temporal Constraints}
\begin{figure}[tbhp!]
    \centering
    \includegraphics[width=0.99\linewidth]{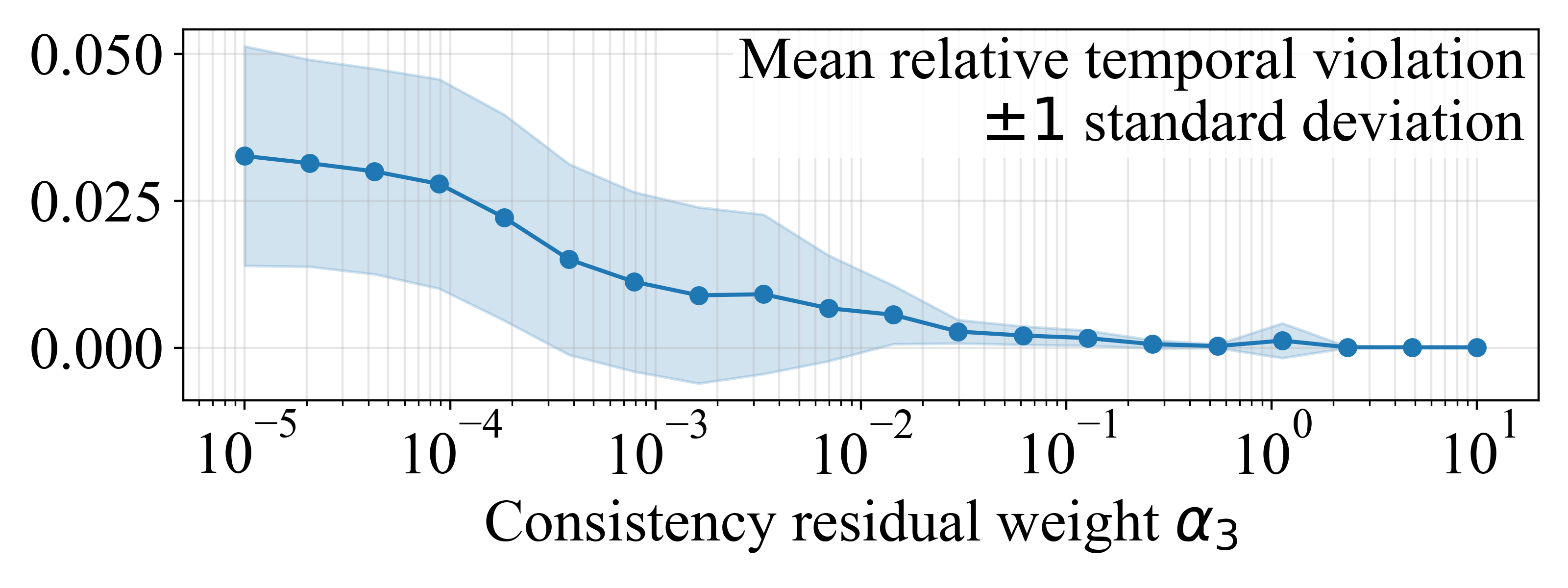}
    \caption{Mean relative violation of corridor travel-time bounds as a function of the consistency residual weight \(\alpha_3\). The shaded region indicates one standard deviation about the mean.}
    \label{fig:temporal_violation_vs_c1}
\end{figure}
\begin{figure}[tbhp!]
    \centering
    \includegraphics[width=0.99\linewidth]{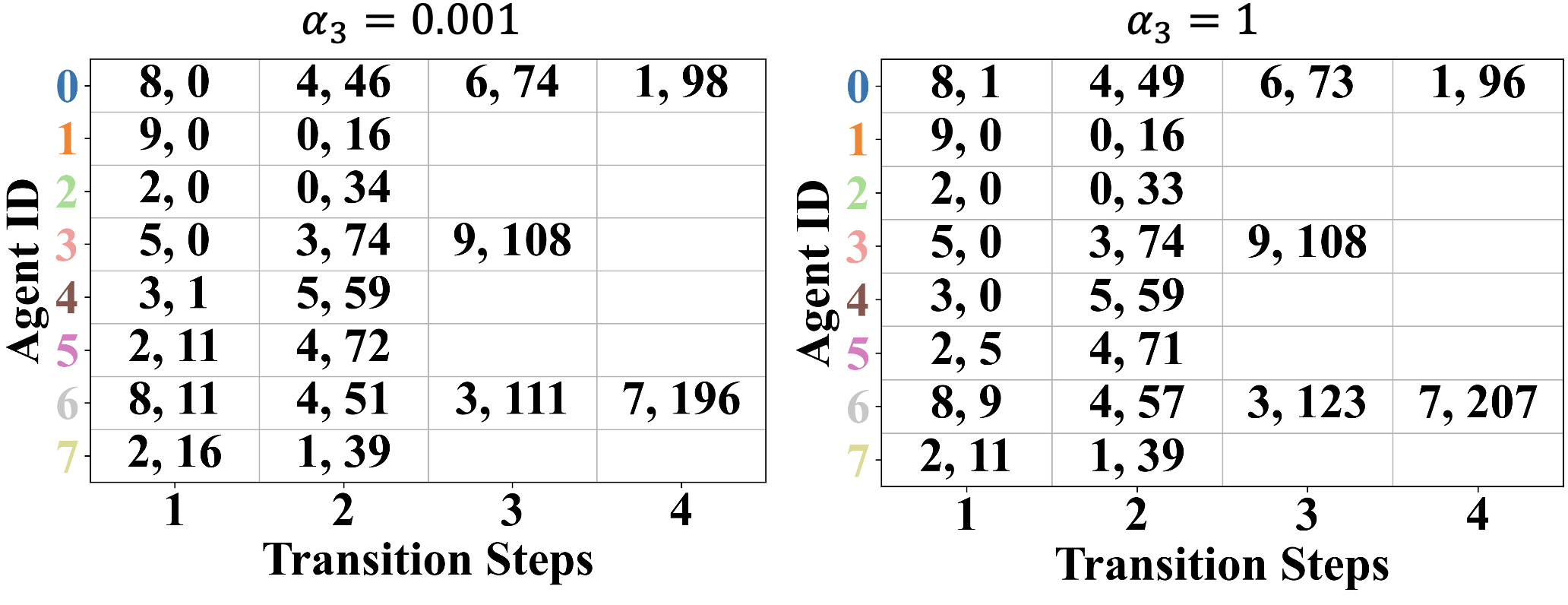}
    \caption{Routes and waypoint schedules for the same eight agents at \(\alpha_3=10^{-3}\) (left) and \(\alpha_3=1\) (right). Each entry gives the waypoint and its scheduled visit time in seconds.}        \label{fig:temporal_constraint_violation_na8_nw10}
\end{figure}
We examine how the consistency residual weight \(\alpha_3\) affects
compliance with the travel-time bounds along a selected route. A larger
weight penalizes discrepancies between the scheduled duration of each
corridor traversal and the duration implied by the corridor length and
the agent's stage speed. Figure~\ref{fig:temporal_violation_vs_c1} shows that increasing
\(\alpha_3\) from \(10^{-5}\) to \(10\) reduces the mean relative
temporal violation by more than an order of magnitude. The mean is
approximately \(0.033\) at \(\alpha_3=10^{-5}\) and is
indistinguishable from zero at the scale of the figure at
\(\alpha_3=10\). 

The schedules in
Fig.~\ref{fig:temporal_constraint_violation_na8_nw10} illustrate the physical
significance of this trend for agent \(a_6\) at two intermediate
weights, \(\alpha_3=10^{-3}\) and \(\alpha_3=1\).
The schedule for agent \(a_6\) in
% Figure.~\ref{fig:temporal_constraint_violation_na8_nw10} illustrates the physical significance of this reduction. 
Agent \(a_6\) has a minimum speed of
\(0.4777\,\mathrm{m/s}\) and a maximum speed of \(68.5730\,\mathrm{m/s}\).
Its route begins with the \(3233.52\,\mathrm{m}\) corridor from
waypoint~\(8\) to waypoint~\(4\), followed by the \(4465.39\,\mathrm{m}\)
corridor from waypoint~\(4\) to waypoint~\(3\). Even at its maximum
speed, the agent requires \(47.15\,\mathrm{s}\) for the first corridor
and \(65.12\,\mathrm{s}\) for the second. At \(\alpha_3=10^{-3}\), the
schedule allows only \(40\) and \(60\,\mathrm{s}\), respectively.
Meeting these times would require average speeds of \(80.84\) and
\(74.42\,\mathrm{m/s}\), both above the agent's maximum. At \(\alpha_3=1\), agent \(a_6\) follows the same route, but the
scheduled traversal times increase to \(48\) and \(66\,\mathrm{s}\).
The corresponding average speeds of \(67.37\) and
\(67.66\,\mathrm{m/s}\) both lie within the agent's speed limits.

This example illustrates how our reformulation enforces route-dependent temporal constraints. The stage speed \(v_a^k\) is bounded independently
of the route, while the length \(\ell_{ij}\) of the selected corridor determines the travel time implied by that speed. Increasing \(\alpha_3\) drives the consistency residual toward zero. When it vanishes, the scheduled duration satisfies \(\theta_{aj}-\theta_{ai}=\ell_{ij}/v_a^k\), and the speed bounds therefore imply the original travel-time requirement on that corridor,
\[
    \frac{\ell_{ij}}{v_a^{\max}}
    \leq \theta_{aj}-\theta_{ai}
    \leq \frac{\ell_{ij}}{v_a^{\min}} .
\]

\subsection{Effect of Conflict Relaxation Constraints}

\begin{figure}
    \centering
    \includegraphics[width=0.9\linewidth]{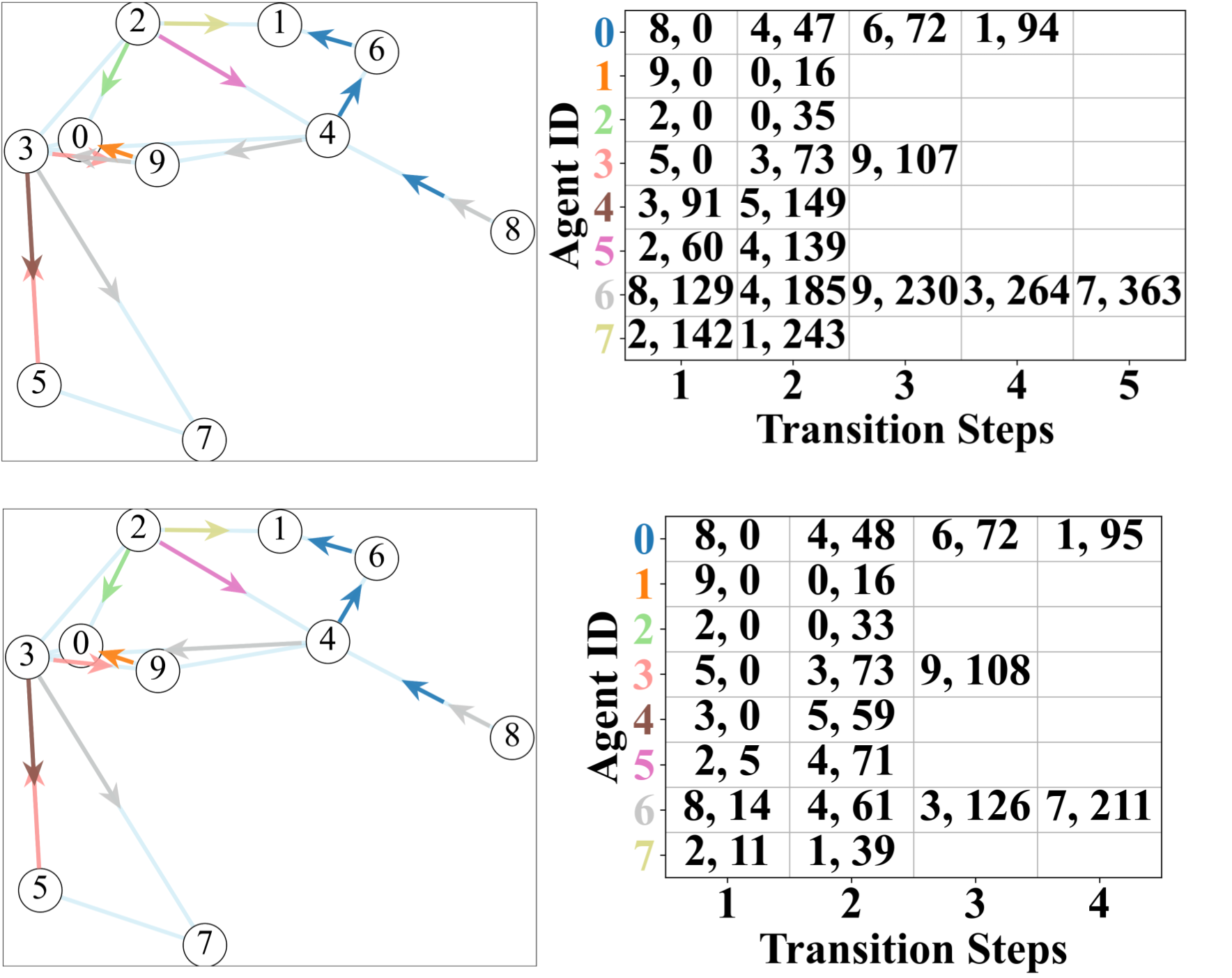}
    \caption{Routes and schedules for eight agents on a ten-waypoint network using CBF-static (top) and CBF (bottom). Left: numbered circles denote waypoints, pale edges indicate network connectivity, and colored arrows show agent routes and travel directions. Right: rows identify agents and columns indicate successive route positions; each entry lists the waypoint index and scheduled visit time in seconds. Agent colors are consistent across all panels.}
    \label{fig:Collision_relax}
\end{figure}

Figure~\ref{fig:Collision_relax} illustrates how a \(\beta\)-dependent
relaxation of waypoint separation improves joint routing and scheduling.
At each annealing stage, both methods hold \(\beta\) fixed, solve a
continuous optimization problem over waypoint schedules and stage
speeds, and use the resulting solution to initialize the next stage.
CBF-static enforces the original separation requirement at every stage.
Consequently, while two agents continue to share a waypoint, a
continuous schedule update cannot move between the two feasible passage
orders without violating the constraint. CBF relaxes separation at low
\(\beta\) and progressively tightens it as \(\beta\) increases. Early
stages can therefore revise the passage order while alternative routes
still carry appreciable probability. At waypoint~\(1\), CBF schedules
\(a_7\) ahead of \(a_0\), reversing their order under CBF-static.
Both agents retain their routes, yet \(a_7\)'s completion time falls
from \(243\) to \(39\,\mathrm{s}\), while \(a_0\) finishes only
\(1\,\mathrm{s}\) later. Agent \(a_6\) benefits from a change in both
route and schedule. It departs \(115\,\mathrm{s}\) earlier and follows
\(8\to4\to3\to7\), bypassing waypoint~\(9\). Its time from departure
to destination also decreases by \(37\,\mathrm{s}\), bringing its
completion time from \(363\) to \(211\,\mathrm{s}\). Together, the
gains for \(a_7\) and \(a_6\) account for \(356\,\mathrm{s}\) of the
\(514\,\mathrm{s}\) reduction in total completion time, from \(1146\)
to \(632\,\mathrm{s}\) (\(44.9\%\)).

\subsection{Computational benefit of pruning}

\begin{figure}[t]
    \centering
    \includegraphics[width=0.99\linewidth]{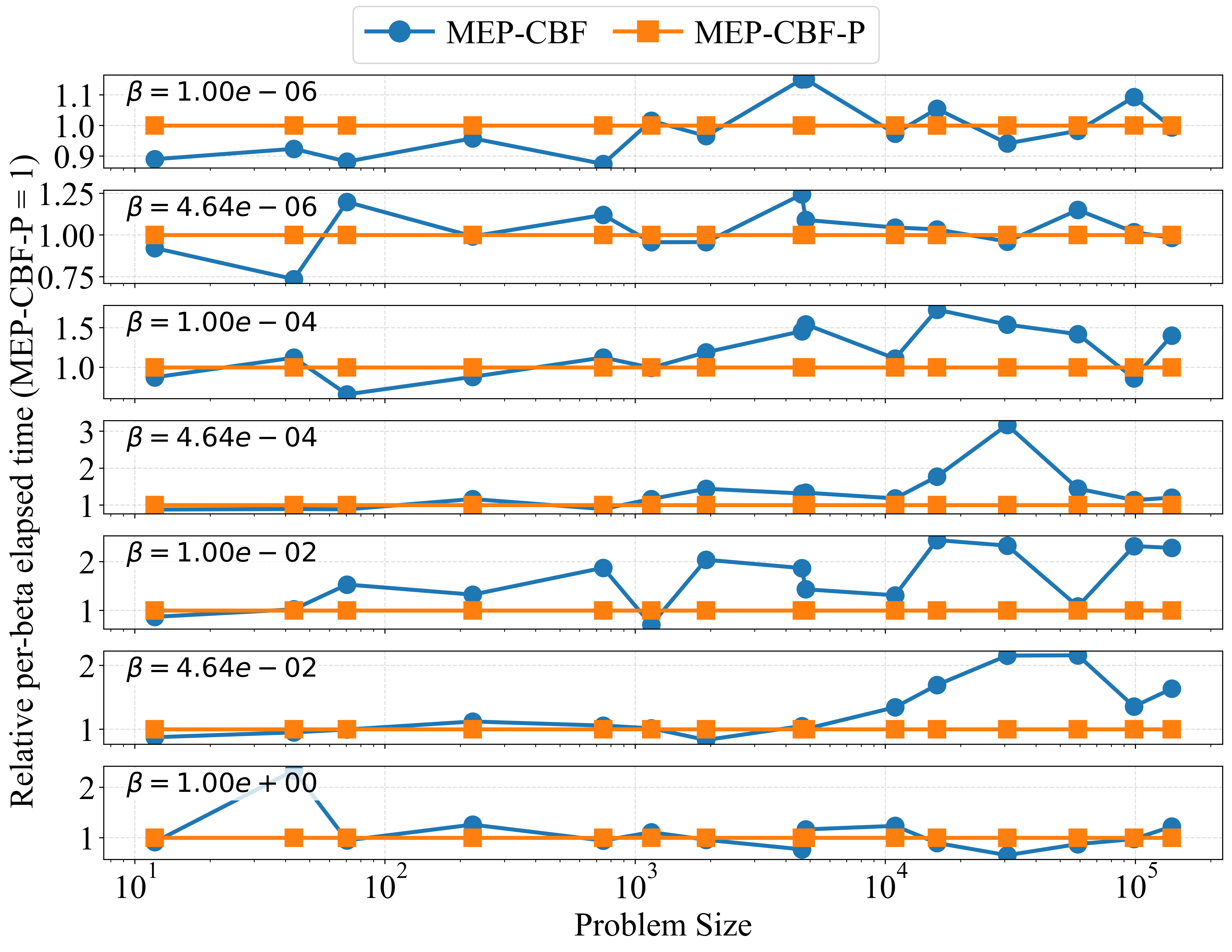}
    \caption{Runtime at seven fixed annealing parameters for MEP-CBF (blue circles) and MEP-CBF-P (orange squares). The horizontal axis shows problem size on a logarithmic scale. Each runtime is normalized by the corresponding MEP-CBF-P runtime, placing its curve at unity. Blue values above unity indicate a speedup from pruning, while values below unity indicate that the unpruned method is faster. Vertical-axis scales differ across panels.}
    \label{fig:beta_runtime_comparison}
\end{figure}

We evaluate pruning by comparing the per-stage runtimes of MEP-CBF-P and MEP-CBF across annealing parameters and problem sizes (see Figure~\ref{fig:beta_runtime_comparison}). At $\beta=10^{-6}$ and $4.64\times10^{-6}$, their runtimes are broadly comparable, with pruning occasionally increasing runtime. Its advantage becomes clearer at intermediate stages, particularly for larger problems. At $\beta=10^{-4}$, pruning achieves a speedup of approximately $1.7$ near problem size $P=1.6\times10^4$. The maximum speedup reaches approximately $3.2$ at $\beta=4.64\times10^{-4}$ near $P=3\times10^4$. At $\beta=10^{-2}$, pruning improves runtime across most evaluated sizes, with speedups reaching approximately $2.4$. At $\beta=4.64\times10^{-2}$, smaller problems show little improvement, whereas instances near $P=3\times10^4$--$6\times10^4$ achieve speedups exceeding $2$. At $\beta=1$, the advantage diminishes, and neither method consistently outperforms the other.

These observations indicate that pruning is most useful for larger problems during intermediate annealing stages. At these stages, routing probabilities have differentiated sufficiently to identify unlikely agent interactions, while multiple routing alternatives remain active. Removing these interactions reduces the cost of processing collision-avoidance constraints, particularly when the number of potential agent pairs is large. At small $\beta$, broadly distributed routing probabilities leave few interactions below the pruning threshold, limiting these savings. For smaller problems, the overhead of computing visiting probabilities and constructing the reduced constraint set can outweigh the reduction in optimization effort. At large $\beta$, routing probabilities are already concentrated in both methods, making explicit pruning less advantageous. Pruning therefore provides its greatest benefit when many interactions remain computationally relevant but only a subset has appreciable visiting probability.

\begin{figure}
    \centering
    \includegraphics[width=0.9\linewidth]{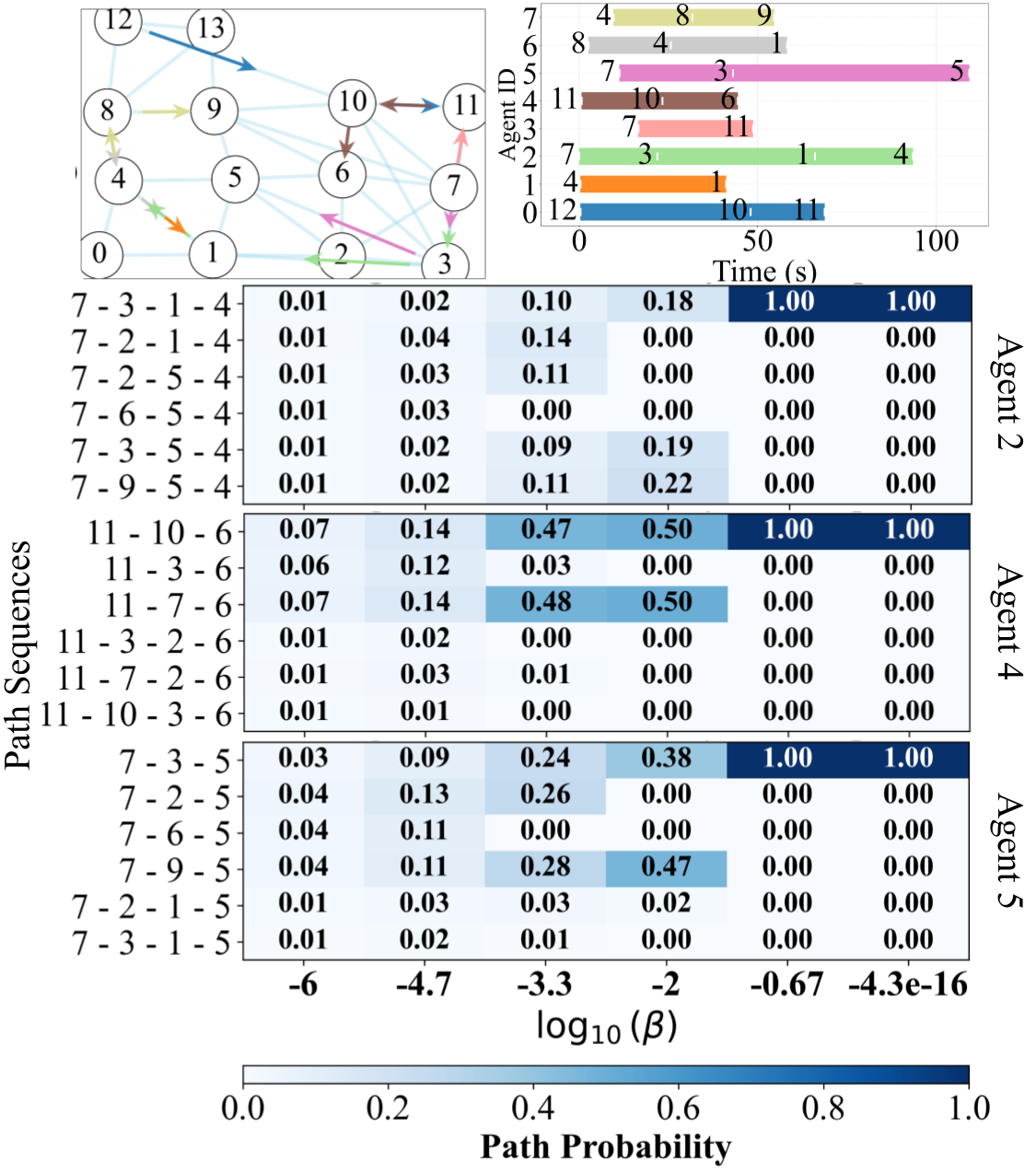}
    \caption{Evolution of path-selection probabilities during annealing. Top left: network and selected routes for eight agents and 14 waypoints. Top right: corresponding schedules, with matching agent colors and waypoint labels positioned at arrival times. Bottom: path-probability heatmaps for Agents~2, 4, and~5 (top to bottom), each showing six candidate waypoint sequences as $\beta$ increases from $10^{-6}$ to $1$. Cell values and blue shading indicate probabilities. Annealing progressively concentrates probability on a single route while retaining competing alternatives and allowing preference reversals at intermediate stages. By $\beta\approx0.22$, each agent selects its first displayed path. Since only six paths per agent are shown, column probabilities need not sum to one.}
    \label{fig:beta_evolution}
\end{figure}

\subsection{Effect of Annealing Process (Figure~\ref{fig:beta_evolution})}

The path-probability heatmaps illustrate how MEP and deterministic annealing balance exploration and route selection. At low $\beta$, entropy spreads probability across alternative paths, though not necessarily uniformly. As $\beta$ increases, its influence diminishes, concentrating probability on routes favored by the jointly optimized costs and constraints. Agents~2, 4, and~5 have overlapping candidate routes; notably, node~7 is the shared starting node of Agents~2 and~5 and lies on a candidate route for Agent~4.
Agent~4 retains two competing routes, $11$--$10$--$6$ and $11$--$7$--$6$, with probabilities approximately $0.5$ at intermediate annealing stages. By $\beta\approx0.22$, it selects the former with probability $1.00$, avoiding node~7. Agents~2 and~5 also exhibit changes in route preference. At $\beta=0.01$, Agent~2 assigns probabilities $0.22$ and $0.19$ to routes $7$--$9$--$5$--$4$ and $7$--$3$--$5$--$4$, exceeding the $0.18$ assigned to its eventual selection, $7$--$3$--$1$--$4$. Similarly, Agent~5 favors $7$--$9$--$5$ with probability $0.47$ over its eventual selection, $7$--$3$--$5$, at $0.38$. Both final selections reach probability $1.00$ by $\beta\approx0.22$.
These transitions show how annealing preserves alternatives and permits preference reversals, enabling flexible coordination among agents with overlapping routes.

The experiments indicate that joint route–schedule optimization reduces delays associated with fixed paths and priorities, while the CBF solver and policy-based pruning improve computational performance on larger instances. The illustrative examples show how alternative traversal orders and changing route preferences contribute to these improvements. These gains must be assessed together with final-schedule feasibility: finite consistency penalties, numerical integration, and omitted interactions can leave residual violations that require explicit validation.

% \begin{figure}
%     \centering
%     \includegraphics[width=0.99\linewidth]{network_plot_cbf_14_8.png}
%     \caption{Caption}
%     \label{fig:network_plot_cbf_14_8}
% \end{figure}
% \begin{figure}
%     \centering
%     \includegraphics[width=0.99\linewidth]{agent_schedule_plot_cbf_14_8.png}
%     \caption{Caption}
%     \label{fig:agent_schedule_plot_cbf_14_8}
% \end{figure}
% \begin{figure}
%     \centering
%     \includegraphics[width=0.99\linewidth]{agent_2_path_probability_vs_beta.png}
%     \caption{Caption}
%     \label{fig:agent_7_path_probability_vs_beta}
% \end{figure}

% \begin{figure}
%     \centering
%     \includegraphics[width=0.99\linewidth]{agent_5_path_probability_vs_beta.png}
%     \caption{Caption}
%     \label{fig:agent_5_path_probability_vs_beta}
% \end{figure}

% \begin{figure}
%     \centering
%     \includegraphics[width=0.99\linewidth]{agent_4_path_probability_vs_beta.png}
%     \caption{Caption}
%     \label{fig:placeholder}
% \end{figure}

\section{Conclusion}
\label{sec:conclusion}
This paper presented a unified MEP-CBF framework for joint routing and scheduling in multi-agent networks. Auxiliary variables and connected collision-avoidance relaxations enable exploration of routes and traversal orders without explicit path-dependent constraint enumeration or additional binary variables. Annealing progressively recovers collision-free regions, while Bellman-type recursions support efficient optimization. Experiments demonstrate high-quality solutions compared with Gurobi, travel-time reductions of $6\%$--$26\%$ over sequential heuristics, and up to $10.0\times$ speedup over MEP-SLSQP, including successful solutions to larger scenarios where these solvers fail. Future work will address discretization-induced separation violations and extend the framework to network disruptions and uncertain travel times.


%%%%%%%%%%%%%%%%%%%%%%%%%%%%%%%%%%%%%%%%%%%%%%%%%%%%%%%%%%%%%%%%%%%%%%%%%%%%%%%%

%%%%%%%%%%%%%%%%%%%%%%%%%%%%%%%%%%%%%%%%%%%%%%%%%%%%%%%%%%%%%%%%%%%%%%%%%%%%%%%%

%%%%%%%%%%%%%%%%%%%%%%%%%%%%%%%%%%%%%%%%%%%%%%%%%%%%%%%%%%%%%%%%%%%%%%%%%%%%%%%%
\section*{APPENDIX}

\paragraph{Proof of Lemma~\eqref{lemma:visiting_probability_theorem}}
\label{app:pruning_theorem}
Since $\chi_{aj}$ is the probability that agent $a$ visits node $j$ in at least one path $\gamma \in \mc P\rb{s_a,\Delta_a}$,
\(
    \chi_{aj}
    = 1-\mathbb{P}\!\left(j\notin\gamma,\ \forall\gamma\in\mc P\rb{s_a,\Delta_a}\right).
\)
Let $H^0_{aj}(s_a)$ denote this avoidance probability, so that
$\chi_{aj}^s=1-H^0_{aj}(s_a)$. Under the Markovian assumption on $\pi^a\rb{\gamma}$,
\(
    H^0_{aj}(s_a)
    = \sum_{\substack{
        \rb{\gamma_1,\dots,\gamma_K}\in\mc P\rb{s_a,\Delta_a}\\
        \gamma_k\neq j,\ \forall k=1,\dots,K}}
      \prod_{k=0}^{K-1}\pi_k^a(\gamma_{k+1}\mid\gamma_k).
\)
To avoid explicit path enumeration, let $H^k_{aj}(\gamma_k)$ denote the probability of avoiding $j$ in any continuation from $\gamma_k$ at stage $\Gamma_k$. Then
\(
    H^k_{aj}(\gamma_k)
    = \sum_{\gamma_{k+1}\neq j}
       \pi_k^a(\gamma_{k+1}\mid\gamma_k)
       H^{k+1}_{aj}(\gamma_{k+1})
       \label{eq:Qij_k_DP_equations}\\
    = \sum_{\gamma_{k+1}}
       \pi_k^a(\gamma_{k+1}\mid\gamma_k)
       H^{k+1}_{aj}(\gamma_{k+1})
       -\pi_k^a(j\mid\gamma_k)H^{k+1}_{aj}(j).
       \nonumber
\)
The terminal condition is
$H^K_{aj}\rb{\Gamma_K}=\mathbf{1}\rb{\gamma_K\neq j}$,
since visiting $j$ at the final stage violates avoidance.

\section*{ACKNOWLEDGMENT}
We acknowledge the support of  National Aeronautics and Space Administration under Grant NASA 80NSSC22M0070 for this work.

% The preferred spelling of the word ÒacknowledgmentÓ in America is without an ÒeÓ after the ÒgÓ. Avoid the stilted expression, ÒOne of us (R. B. G.) thanks . . .Ó  Instead, try ÒR. B. G. thanksÓ. Put sponsor acknowledgments in the unnumbered footnote on the first page.

% \section*{Acknowledgments}
% This should be a simple paragraph before the References to thank those individuals and institutions who have supported your work on this article.


% \section{References Section}
% You can use a bibliography generated by BibTeX as a .bbl file.
%  BibTeX documentation can be easily obtained at:
%  http://mirror.ctan.org/biblio/bibtex/contrib/doc/
%  The IEEEtran BibTeX style support page is:
%  http://www.michaelshell.org/tex/ieeetran/bibtex/
 
% You can manually copy in the resultant .bbl file and set second argument of $\backslash${\tt{begin}} to the number of references
%  (used to reserve space for the reference number labels box).

\small{
\bibliographystyle{ieeetr}
\bibliography{ref}
}

\end{document}